\documentclass[a4paper,11pt]{article}
\pdfoutput=1
\usepackage{jcappub}
\usepackage{amssymb,amsmath,mathrsfs,enumerate}
\usepackage{graphicx,rotate,multicol}
\usepackage{float}

\usepackage{subfig}

\usepackage{slashed}
\usepackage{mathtools}
\usepackage{multirow}
\usepackage{parskip}
\usepackage{booktabs}

\allowdisplaybreaks

\title{\boldmath Accretion modified quenched superradiance of black holes}

\author[1,2]{Indra Kumar Banerjee}
\affiliation[1]{The Institute of Mathematical Sciences, Taramani, 600113 Chennai, India}
\affiliation[2]{Homi Bhabha National Institute, Training School Complex, Anushakti Nagar, Mumbai 400094,
India}

\emailAdd{indrakumarb@imsc.res.in}

\abstract{We investigate the effects of accretion on quenched superradiance around rotating black holes, considering both scalar- and vector-mediated scenarios. In particular, we study the interplay between bosonic superradiance, fermion production and black-hole accretion. We find that, while accretion has little effect on the initial growth and balanced phases, it can significantly modify the subsequent depletion phase by reactivating superradiance. This can give rise to an additional quasi-steady phase, during which fermion production and the associated emission can be sustained over much longer timescales. We further develop a semi-analytical approach to extend the numerical evolution to astrophysical timescales and discuss the implications of our findings for probing interactions between ultra-light bosons and fermions around supermassive black holes.}

\begin{document}
\maketitle
\flushbottom


\section{Introduction}
\label{sec:intro}
Recent discoveries of supermassive black holes (SMBHs)~\cite{CEERSTeam:2023qgy, Natarajan:2023rxq, Schneider:2023xxr, 2026Natur.649..574R, Vaida:2025sdr} have opened a window to a hitherto untapped regime of astroparticle cosmology, particularly in light of current and upcoming observational facilities for gravitational waves~\cite{Authors:2026fov, ET:2019dnz, Evans:2021gyd, Babak:2021mhe, NANOGrav:2023gor, EPTA:2023fyk, Reardon:2023gzh, Xu:2023wog, Ajith:2024mie}, neutrinos~\cite{IceCube:2014gqr, Hyper-Kamiokande:2018ofw, GRAND:2018iaj, RNO-G:2020rmc, KM3NeT:2024ecf}, and electromagnetic signals~\cite{2023PASP..135e8001M, EUCLID:2011zbd, Spergel:2015sza, SimonsObservatory:2018koc, EventHorizonTelescope:2019dse}. Moreover, the possibility of obtaining well-constrained values of the masses, spins, and accretion rates of these black holes allows us to test and constrain existing and new beyond the Standard Model (BSM) mechanisms at an unprecedented level. Since a number of these black holes are inferred to possess substantial angular momentum~\cite{Reynolds:2013qqa, Reynolds:2020jwt, Sisk-Reynes:2026rsq}, they provide potential laboratories to confirm or constrain various aspects of superradiance around Kerr black holes.

Superradiance around a Kerr black hole is a phenomenon through which bosons of appropriate mass (see Sec.~\ref{sec:SR_outline}) can form a cloud around the black hole at the expense of its angular momentum and mass~\cite{Penrose:1971uk, Zeldovich:1971ffh, Detweiler:1980uk, Cardoso:2005vk}. When the superradiance condition is satisfied and the instability has sufficient time to grow, a significant boson cloud can develop around the black hole~\cite{Detweiler:1980uk, Cardoso:2005vk}. Therefore, the detection of such clouds could provide compelling evidence for the existence of bosons within the appropriate mass range, while their non-detection can place constraints on the corresponding boson parameter space under suitable astrophysical assumptions. However, recent literature shows that, in the presence of interactions between these bosons and other BSM degrees of freedom, the scenario may deviate significantly from the \textit{vanilla} superradiance picture~\cite{Chen:2023vkq, Banerjee:2024knt}. These special cases are termed \textit{quenched} superradiance of black holes~\cite{Banerjee:2024knt}, and specific BSM models can, in turn, give rise to detectable neutrino fluxes through fermion production from the bosonic cloud. Therefore, it is imperative to build a framework to investigate whether there are any hints of such BSM degrees of freedom through the study of observed SMBHs. However, in the most general case, there can be three competing effects: (i) superradiance via BSM bosons, (ii) quenching through interactions with other BSM degrees of freedom, and (iii) accretion, since these SMBHs do not exist in isolation. Existing studies have primarily focused either on the first two effects, i.e., superradiance and quenching~\cite{Chen:2023vkq, Banerjee:2024knt, Banerjee:2025ddr, Banerjee:2026foq}, or on the first and the third, i.e., superradiance and accretion~\cite{Hui:2022sri, Guo:2025dkx}. In this work, we develop a framework incorporating all three effects simultaneously.

We consider thin-disc accretion onto black holes and build a framework to incorporate bosonic superradiance, quenching via fermion production, and accretion into the dynamical evolution of the black-hole properties. To illustrate our results, we consider benchmark cases for both scalar- and vector-mediated superradiance. We control the boson-fermion interaction strength through the corresponding coupling constants, while the accretion rate is parametrised by the Eddington ratio.

This article is organised as follows: in Sec.~\ref{sec:SR_outline}, we recap the traditional case of superradiance around rotating black holes before moving on to the quenched superradiance scenario, where we demonstrate the effects of quenching using a few benchmark cases. In Sec.~\ref{sec:acc_sec}, we give a brief outline of the thin-disc accretion mechanism. In Sec.~\ref{sec:res}, we discuss our results, particularly the effects of different accretion rates on superradiance and the quenching process. Finally, in Sec.~\ref{sec:conc}, we summarise and conclude.

\section{Black hole superradiance: Overview and Modifications}
\label{sec:SR_outline}
In this section we briefly recap the vanilla superradiance and the quenched superradiance of black holes.
\subsection{Vanilla superradiance}
\label{subsec:vanilla}
In addition to the horizons arising from the coordinate singularity, rotating black holes, or Kerr black holes, possess a region called the ergoregion, where no observer can remain at rest with respect to infinity. However, objects can enter this region and then extract angular momentum from the black hole and exit with energy higher than their initial energy. This is the famous Penrose process, and it is classical in nature~\cite{Penrose:1971uk}. A semiclassical analogue of this mechanism can occur via the amplification of bosons around a rotating black hole, namely black hole superradiance. However, massless bosons cannot form bound structures around a black hole, and as a result, this amplification is not repeatable for a massless boson. However, massive bosons can form bound orbits, and hence repeated amplification may result in an exponential growth of the bosonic field, forming a boson cloud around the black hole. This cloud-black hole system mimics a hydrogen atom and therefore is called a gravitational atom, characterised by the gravitational fine-structure constant, which reads~\footnote{Throughout the article we use $\hbar = c = 1$.}
\begin{align}
	\alpha_g = GM_{\rm BH}m_{\phi/A},
\end{align}
where $G$ is Newton's constant and $m_{\phi}$ ($m_{A}$) is the scalar (vector) boson mass. It is worth noting that superradiance may occur for tensor bosons as well, but we do not discuss that in this article. However, whether a particular level of this cloud receives amplification depends on the threshold relation~\cite{Brito:2015oca}
\begin{align}
	\frac{\alpha_g}{m} < \dfrac{a_*}{2\left(1 + \sqrt{1-a_*^2}\right)}.
\end{align}
under the approximation that the bound-state frequency $\omega \sim m_{\phi/A}$.

In the above relation, $a_* = J_{\rm BH}/GM_{\rm BH}^2$ is the dimensionless spin parameter of the black hole, $J_{\rm BH}$ is the angular momentum of the black hole, and $m$ is the azimuthal quantum number of the gravitational atom. Since the most dominant mode of the atom corresponds to $n = 2,~l=1,~m=1$, we consider $m=1$~\cite{Brito:2015oca}. For extremely large and small values of $\alpha_g$, the superradiant growth is suppressed, and the `sweet spot' generally occurs for intermediate values, usually found around $\alpha_g \sim \mathcal{O}(0.1)$.

During superradiance, the fields can be expressed as~\cite{Brito:2015oca, Baryakhtar:2017ngi, Siemonsen:2022ivj},
\begin{align}
\phi(t) &= \Psi_0(t)e^{1-\alpha_g^2 r/(2r_g)}
\frac{\alpha_g^2 r}{2r_g}
\left(\alpha_g \sin\theta \cos(m_\phi t-\phi)\right), \\[6pt]
A^\mu(t) &= \Psi_0(t)e^{-\alpha_g^2 r/r_g}
\left(
\alpha_g \sin\theta \sin(m_A t-\phi),
\cos(m_A t),
\sin(m_A t),
0
\right).
\end{align}
Here $r_g = GM_{\rm BH}$ is the gravitational radius of the black hole. For the most dominant mode, the scalar and vector superradiance rates, in the small-$\alpha_g$ approximation, are given by~\cite{Detweiler:1980uk},
\begin{align}
\Gamma_{\rm SR}^s = \frac{\alpha_g^8 a_* m_{\phi}}{24}~~~~~ \Gamma_{\rm SR}^v = 4\alpha_g^6 a_* m_A.
\end{align}
Assuming that these bosons do not efficiently interact among themselves or with other degrees of freedom, the governing dynamical equations can in turn be written as~\cite{Brito:2015oca},
\begin{align}
\dot{M_c} &= \Gamma_{\rm SR}M_c,\\
\dot{M_{\rm BH}} &= -\Gamma_{\rm SR}M_c,\\
\dot{J_{\rm BH}} &= -\frac{1}{m_{\phi/A}}\Gamma_{\rm SR}M_c.
\end{align}
It is evident from the above equations that as the mass of the cloud $M_c$ increases, the rate at which it increases also becomes larger, which leads to explosive growth. As the cloud grows, the black hole mass decreases at the same rate. However, the angular momentum also decreases, and once it goes below the threshold, superradiance stops~\footnote{It is worth noting that superradiance only stops for the models with $m=1$, whereas modes with $m>1$ can still superradiate. However, since the superradiance rates of the modes with $m>1$ are drastically lower than that of the most dominant mode, in this study we only consider the $|211\rangle$ mode.}.

The field values and the cloud mass can be related via the energy-momentum-stress tensor, and this approximately takes the form~\cite{Chen:2022kzv},
\begin{align}
M_c =
\begin{cases}
\dfrac{186 \Psi_0^2}{\alpha_g^3 m_{\phi}}, & \text{for scalar}, \\
\dfrac{\pi \Psi_0^2}{\alpha_g^3 m_{A}}, & \text{for vector}.
\end{cases}
\end{align}
Overall, in the vanilla superradiance case, the superradiance growth occurs in an unchecked manner due to the lack of bosonic interactions. Furthermore, the mechanism stops once the threshold is crossed. However, in the presence of interactions between the bosons and other fields, the situation may change via quenching, and a brief overview of quenching is provided below.

\subsection{Quenched superradiance}
\label{subsec:quenched}
If the bosons participating in superradiance have an appreciable interaction with some other degree of freedom, then the growth of the superradiance cloud can be quenched before it can reach the threshold; this is known as `quenched superradiance'. In this study, we consider a boson-fermion interaction, and the quenching occurs via fermionic pair production from the bosonic cloud. Furthermore, we consider interactions of the form \(g_s \phi \overline{f}f\) and \(g_v A^{\mu}\overline{f}\gamma_{\mu}f\), where \(f\) is the fermion with bare mass \(m_f\).

The superradiance starts slowly, and the boson cloud begins forming as in the case of vanilla superradiance. The cloud has to reach a certain threshold value before it can produce fermions. Fermion pair creation occurs via parametric excitation in the case of scalar superradiance~\cite{Greene:1998nh, Kofman:1997yn} and Schwinger pair production in the case of vector superradiance~\cite{Schwinger:1951nm, Grib:1980aih}. Consequently, the required approximate threshold conditions for efficient fermionic pair production can be expressed as \(g_s \phi_0 \gg m_f\) and \(g_v E_A \gg m_f^2\) for the scalar and vector cases, respectively~\cite{Greene:1998nh, Schwinger:1951nm}, where \(E_A \approx m_A |\vec{A}|\). Here, \(\phi_0\) is the time-independent part of the scalar field, and \(E_A\) is the electric-like field associated with the vector boson. Once this threshold is reached, fermion production begins. It is worth mentioning here that the threshold for quenching does not depend only on time but also on the radial distance from the black hole. Specifically, one can define the ratio \(R_{\rm max} = r_{\rm max}/r_g\), where \(r_{\rm max}\) is the maximum radius, at a given instant, up to which fermionic production is allowed. In this work, we have considered \(m_f = 10^{-6}\text{~eV}\) throughout. Furthermore, we have adopted a conservative approach and considered that fermionic pair production starts once \(g_s \phi_0 = 10 m_f\) and \(g_v E_A = 10 m_f^2\) for the scalar and vector cases, respectively. Under these considerations, we find,
\begin{align}
\dfrac{\alpha_g^2}{2}R_{\rm max}^s - \ln R_{\rm max}^s + \ln\left(\dfrac{20 m_f}{\alpha_g^2 g_s \Psi_0}\right) &= 0,\\
R_{\rm max}^v &= -\dfrac{1}{\alpha_g^2}\ln\left(\dfrac{10 m_f^2}{g_v m_A \Psi_0}\right).
\end{align}

Once fermionic pair production begins, superradiance feeds the cloud, while fermion production extracts energy from it, creating a competition. The dynamical evolution equation for the cloud mass becomes~\cite{Chen:2023vkq, Greene:1998nh, Kofman:1997yn, Schwinger:1951nm, Grib:1980aih},
\begin{align}
\dot{M_c} = \Gamma_{\rm SR}M_c - 2E_f\int \Gamma_{s/v} d^3x, 
\end{align}
with
\begin{align}
\Gamma_s = \dfrac{g_s^2 \phi_0^2 m_\phi^2}{48\pi^3}\sqrt{\dfrac{m_\phi}{g_s\phi_0}},~~~~\Gamma_v = \dfrac{g_v^2E_A^2}{48\pi},
\end{align}
where \(\Gamma_s\) and \(\Gamma_v\) are the rates of fermionic pair production for scalar and vector superradiance, respectively, and \(E_f\) is the energy of the fermion. It is worth noting here that the fermions are accelerated to very high energies due to the varying bosonic fields. In particular, this energy can be expressed as \(E_f \approx 0.27g_s\Psi_0\) and \(E_f = 0.35g_v\Psi_0\) for the scalar and vector cases, respectively~\cite{Chen:2023vkq}. The flux of these fermions at a distance \(d\) can, in turn, be expressed as~\cite{Chen:2023vkq},
\begin{align}
\dfrac{d\Phi_f}{dE_f} = \dfrac{2N_f\int\Gamma_{v/s}d^3x}{4\pi d^2 E_f},
\end{align}
where \(N_f\) is the number of fermion species, and we have adopted \(N_f = 1\) throughout.

As long as the rate of energy extraction via fermionic production remains below the rate of superradiant energy supply, the cloud grows; this phase is called the growth phase. Once the two energy rates match, the cloud mass evolution comes to a halt. For stronger interaction strengths, this happens earlier. Therefore, unlike in the vanilla superradiance case, the cloud can no longer grow exponentially and reach the threshold required to stop the superradiance mechanism. This phase is called the balanced phase. Since superradiance is still active in this phase, the black hole mass and spin continue to decrease. Once the spin falls below the threshold required for superradiance to continue, superradiance stops. However, the cloud still exists, and the field value may remain large enough to continue producing fermion pairs until \(R_{\rm max} \leq 1\). This phase is called the depletion phase. Although a tiny fraction of the cloud mass also converts into gravitational waves during this entire process, we have deliberately omitted this contribution since it is negligible compared with the other dynamical processes~\cite{Baryakhtar:2017ngi}.

\subsection{Evolution during quenched superradiance}
\label{subsec: evol_quenched}
In the subsequent part of this section, we consider a few benchmark cases to show the effect of quenching on superradiance for both scalar and vector superradiance.

\subsubsection*{Scalar quenched superradiance}

We consider an initial SMBH mass \(M_{\rm BH,0}=10^{6}M_{\odot}\), with an initial spin \(a_{*,0} = 0.9\), at a distance of \(100~\rm Mpc\) from the observer, with the scalar boson mass \(m_{\phi} = 3\times 10^{-17}~\text{eV}\). In this setup, we consider four cases: no quenching and \(g_s = 8\times 10^{-9},~ 10^{-8},~\) and \(1.2\times 10^{-8}\), to show the effects on the evolution of various quantities.

\begin{figure}[t]
\centering
\includegraphics[width = 0.48\linewidth]{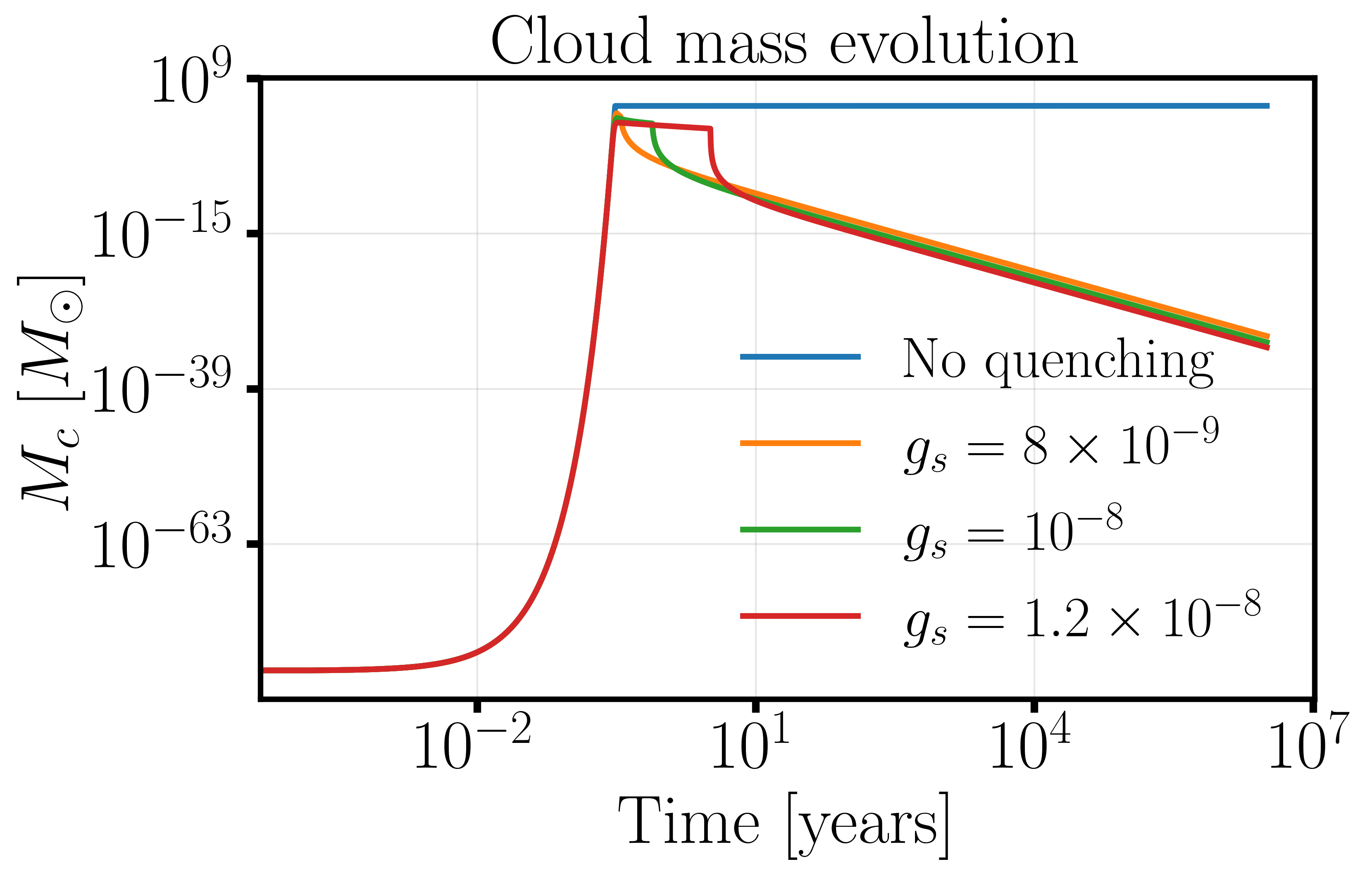}
\includegraphics[width = 0.48\linewidth]{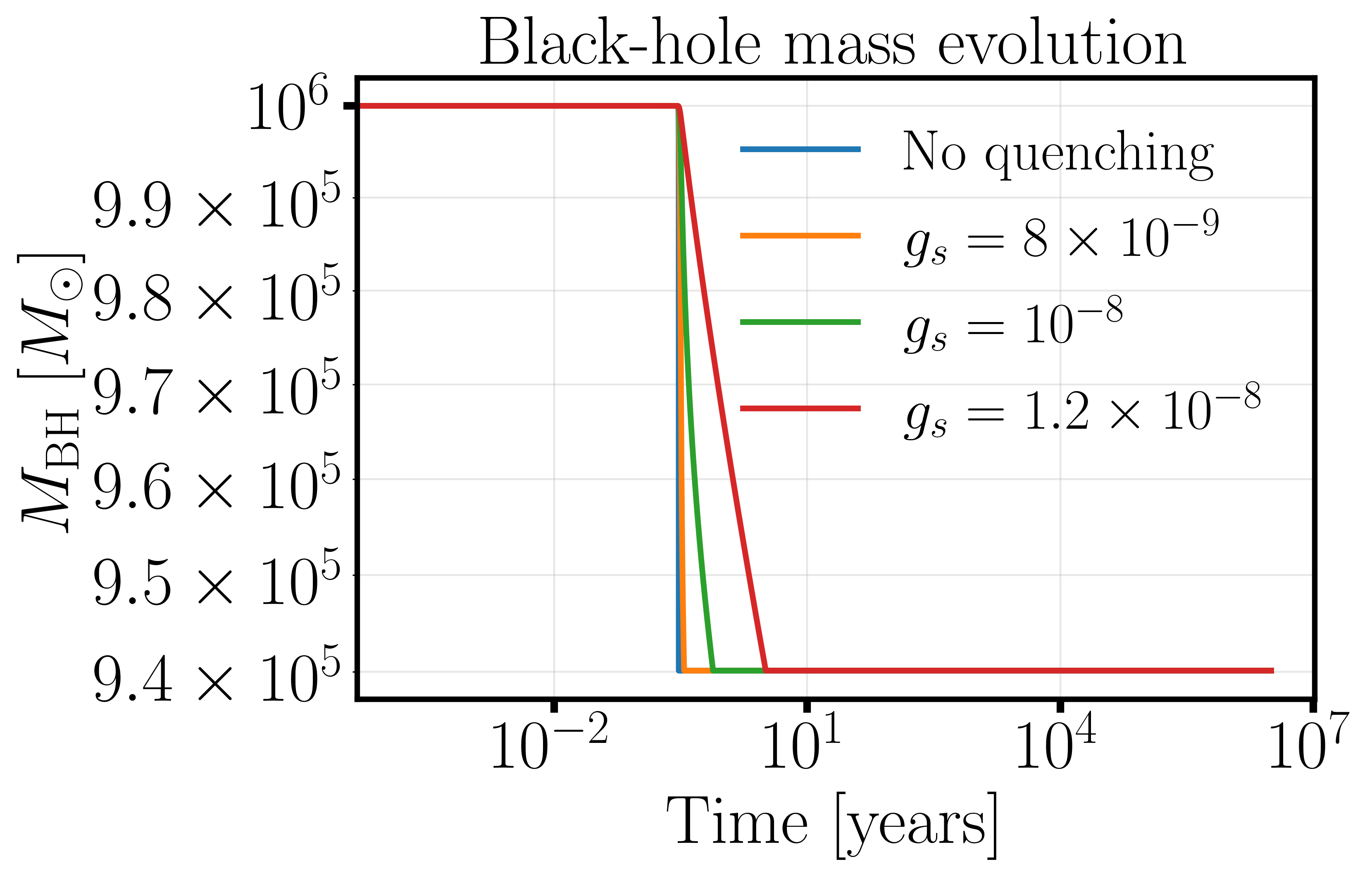}\\
\includegraphics[width = 0.48\linewidth]{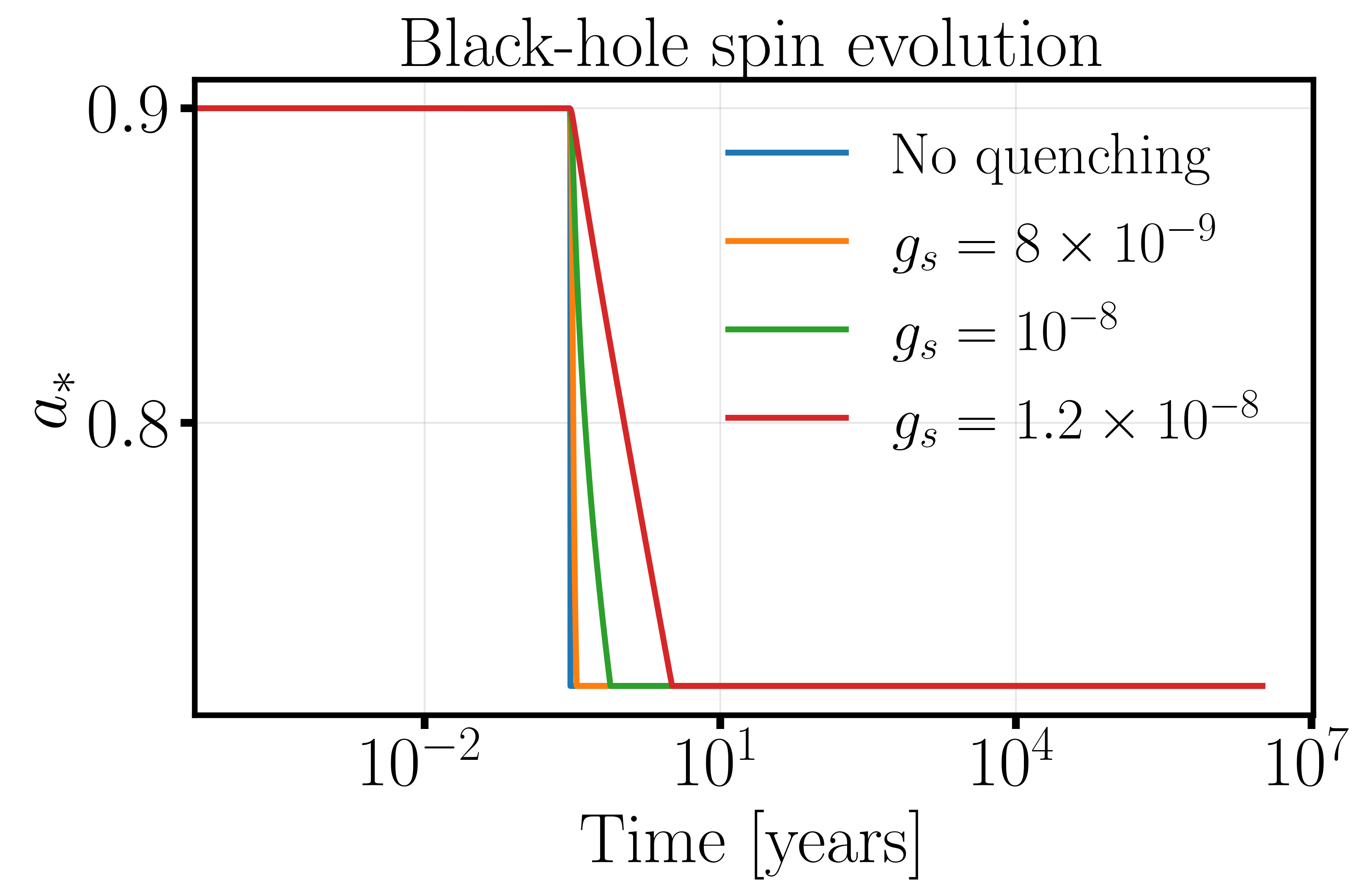}
\caption{The evolution of cloud mass (top-left), black-hole mass (top-right), and black-hole spin (bottom) during scalar superradiance in the absence and presence of quenching.}
\label{fig:sca_qsr_1}
\end{figure}

In Fig.~\ref{fig:sca_qsr_1}, we show the evolution of scalar cloud mass, black-hole mass, and spin for the cases mentioned above. It is evident from the figure that no quenching, i.e., vanilla superradiance, leads to rapid, unchecked growth of the cloud, and subsequently, the growth stops as the black-hole spin goes below the threshold. On the other hand, the presence of scalar-fermion interactions leads to a balanced phase during which the black-hole mass and spin decrease at a much slower rate, as mentioned earlier. Moreover, stronger interactions lead to a longer duration of the balanced phase and slower decay of black-hole mass and spin.

\begin{figure}[t]
\centering
\includegraphics[width = 0.48\linewidth]{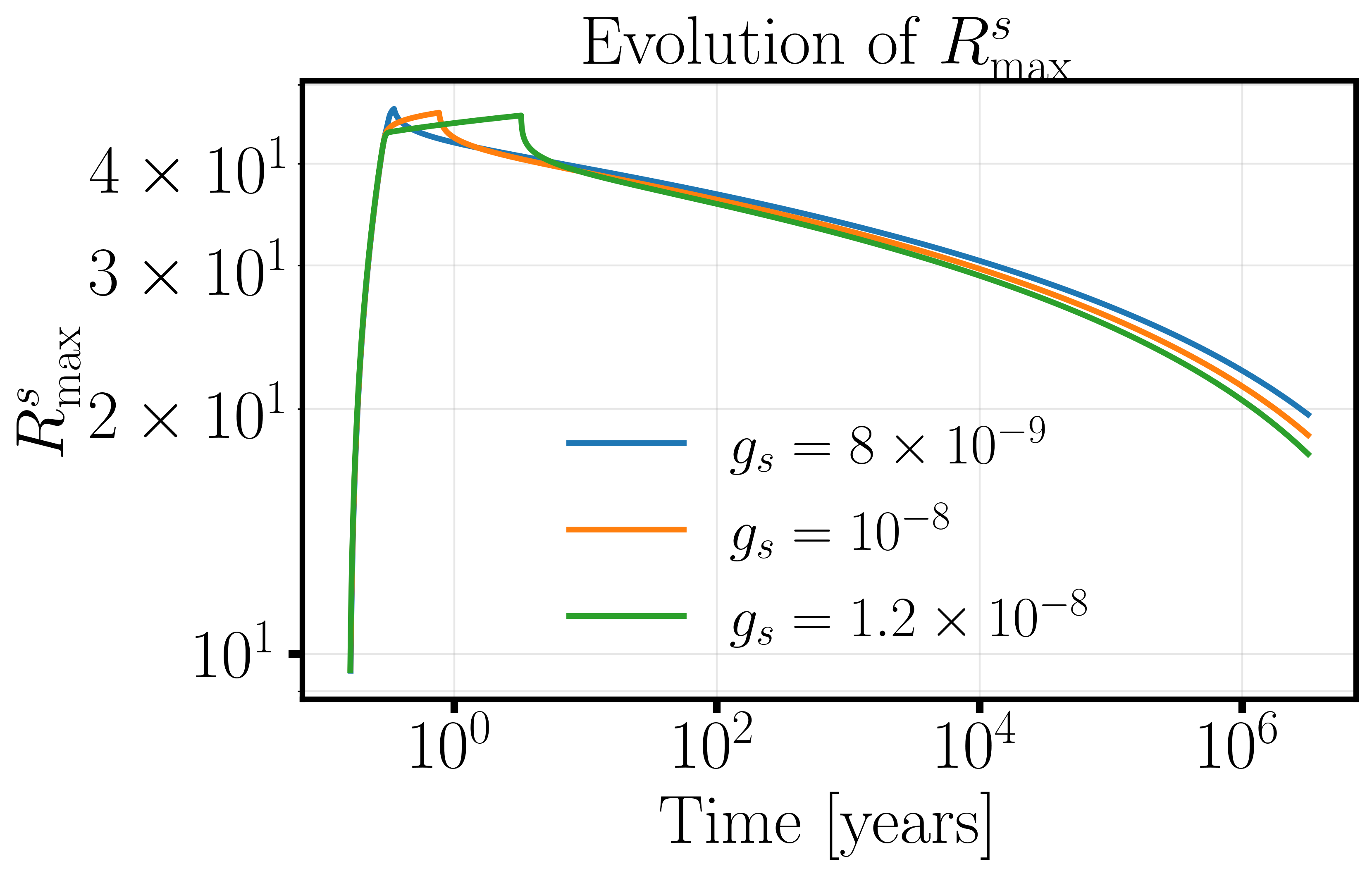}\\
\includegraphics[width = 0.48\linewidth]{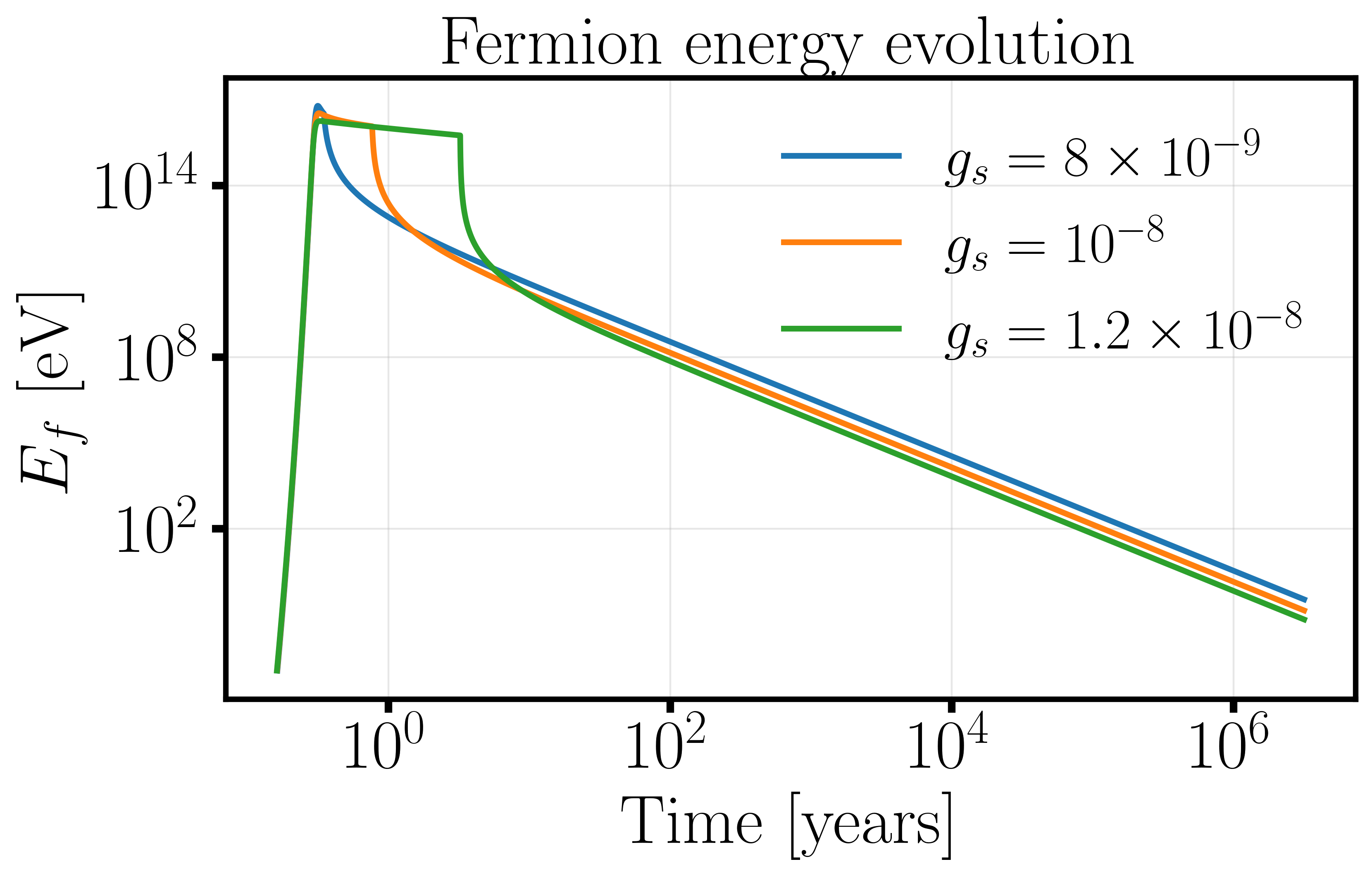}
\includegraphics[width = 0.48\linewidth]{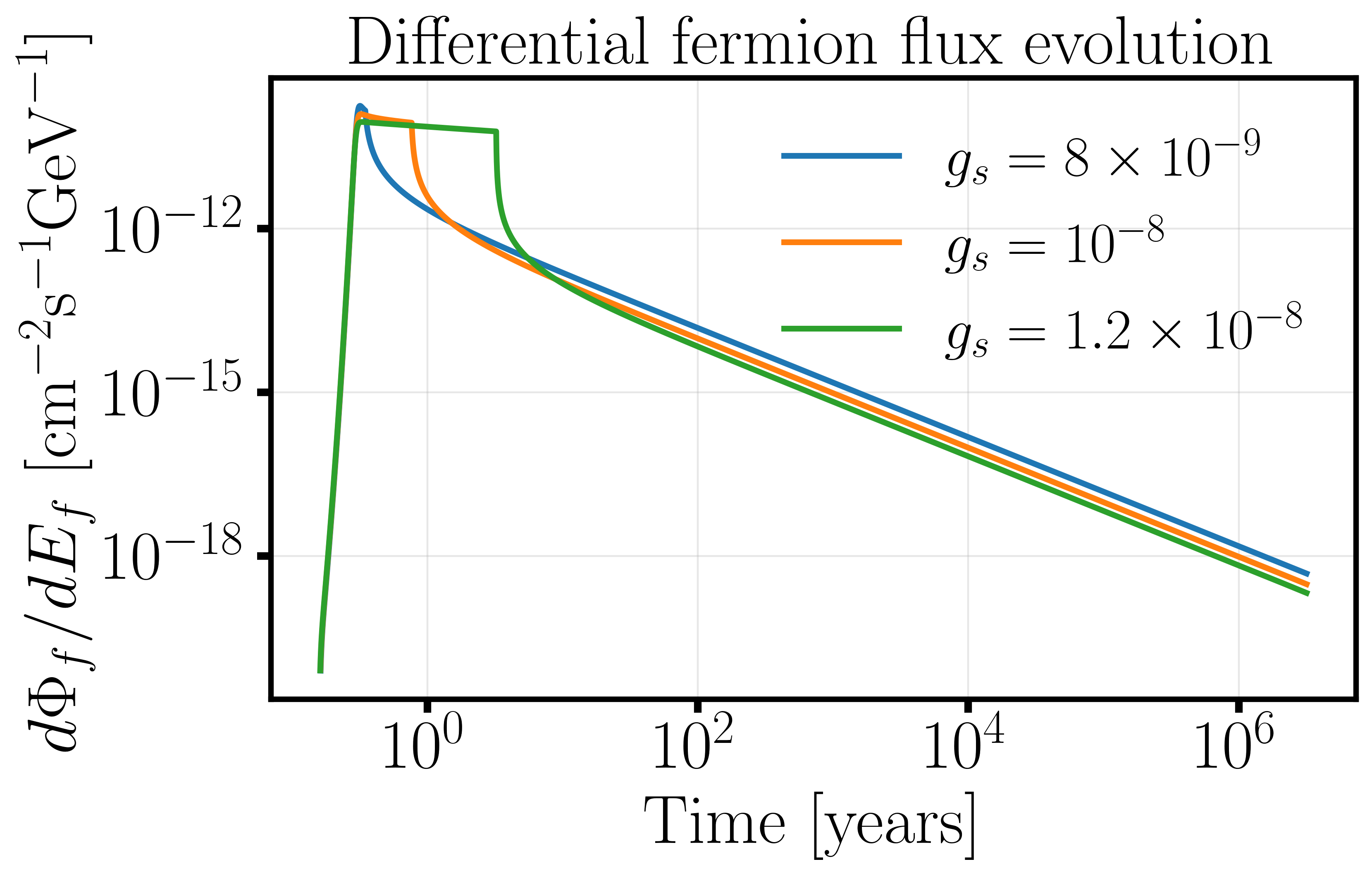}
\caption{The evolution of \(R_{\rm max}^s\) (top), fermion energy (bottom-left), and differential fermion flux (bottom-right) during scalar superradiance in the presence of quenching of different strengths.}
\label{fig:sca_qsr_2}
\end{figure}

In Fig.~\ref{fig:sca_qsr_2}, we show the effect of the strength of the scalar-fermion interaction on \(R_{\max}^s\), fermion energy, and differential fermion flux. As expected, towards the end of the growth phase, all three of these quantities increase rapidly; in the balanced phase, their evolution is much slower, whereas in the depletion phase, all three decrease at a faster rate.

From both of these figures, it is evident that there are two competing effects of the interaction strength on the quantities: stronger interaction strength shortens the growth phase and significantly elongates the balanced phase, but it also halts the cloud mass at a lower value, leading to a lower field value. Hence, we get higher-energy fermions and higher flux values for weaker interactions, and a longer duration of relatively high fermion energy and flux for stronger interactions. The durations of the different phases and the peak value of \(R_{\rm max}^s\) for these illustrative benchmarks have been reported in Table~\ref{Tab1}.

\begin{table}[H]
\centering
\begin{tabular}{|c|c|c|c|c|}
\hline
\(g_s\) & \(\tau_{\rm growth}\) [yr] & \(\tau_{\rm balanced}\) [yr] & \(\tau_{\rm depletion}\) [yr] & \(R_{\rm max,peak}^s\) \\ \hline
\(8\times 10^{-9}\) & \(0.286306\) & \(0.061958\) & \(3.175\times 10^{7}\) & \(46.72\) \\ \hline
\(10^{-8}\) & \(0.282779\) & \(0.483518\) & \(1.819\times 10^{7}\) & \(46.22\) \\ \hline
\(1.2\times 10^{-8}\) & \(0.280199\) & \(2.94916\) & \(1.425\times 10^{7}\) & \(45.86\) \\ \hline
\end{tabular}
\caption{The durations of the growth phase (\(\tau_{\rm growth}\)), balanced phase (\(\tau_{\rm balanced}\)), and depletion phase (\(\tau_{\rm depletion}\)), together with the peak value of \(R_{\rm max}^s\), for the benchmark scalar-fermion interaction strengths during quenched superradiance.}
\label{Tab1}
\end{table}

\subsubsection*{Vector quenched superradiance}

We consider similar benchmark as the previous case, i.e., initial SMBH mass \(M_{\rm BH,0}=10^{6}M_{\odot}\), with an initial spin \(a_{*,0} = 0.9\), at a distance of \(100~\rm Mpc\) from the observer, with the vector boson mass \(m_{A} = 3\times 10^{-17}~\text{eV}\). In this setup as well, we consider four cases: no quenching and \(g_v = 10^{-14},~ 1.2\times 10^{-14},~\) and \(1.5\times 10^{-14}\), to show the effects on the evolution of various quantities.

\begin{figure}[t]
\centering
\includegraphics[width = 0.48\linewidth]{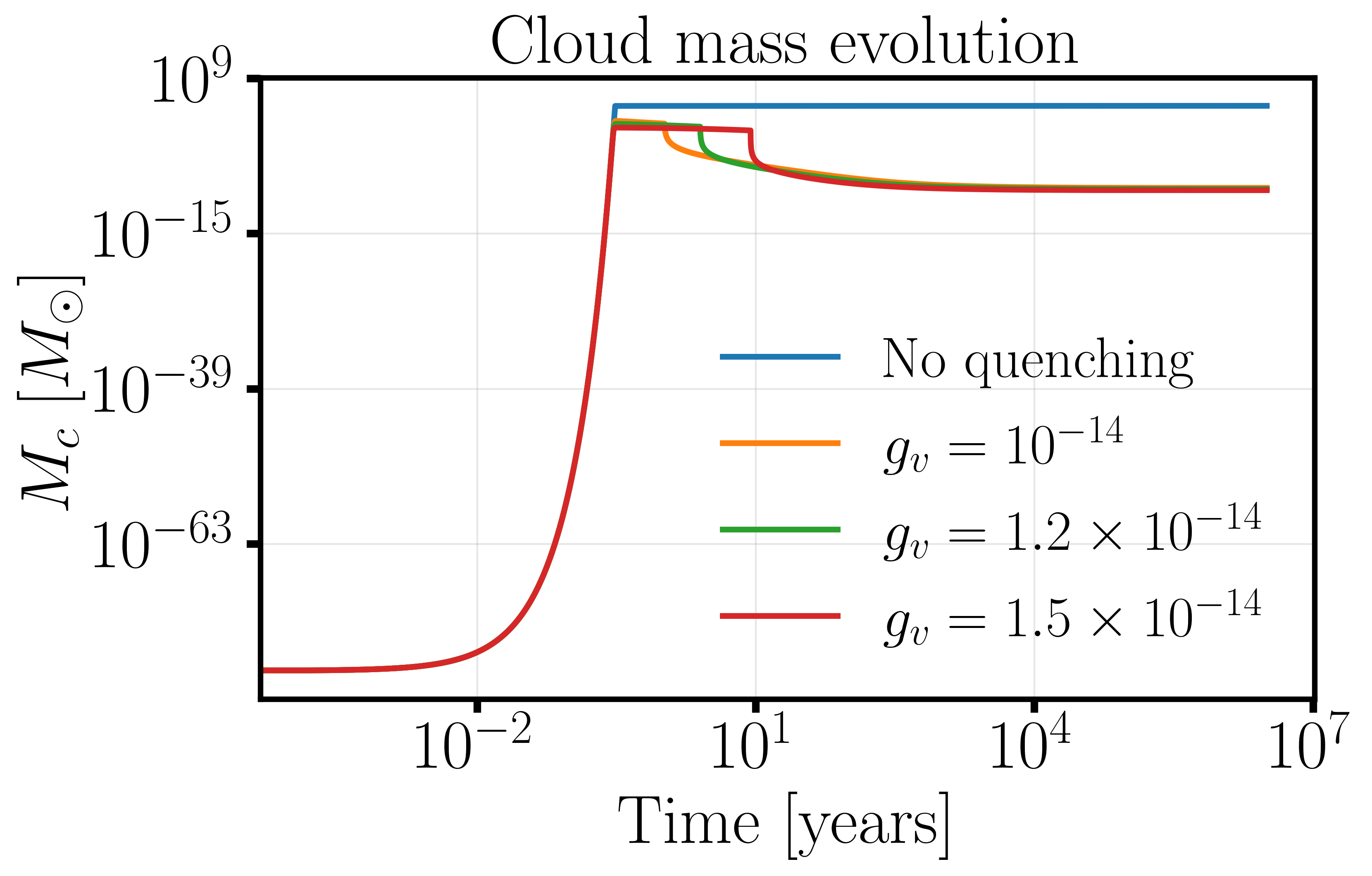}
\includegraphics[width = 0.48\linewidth]{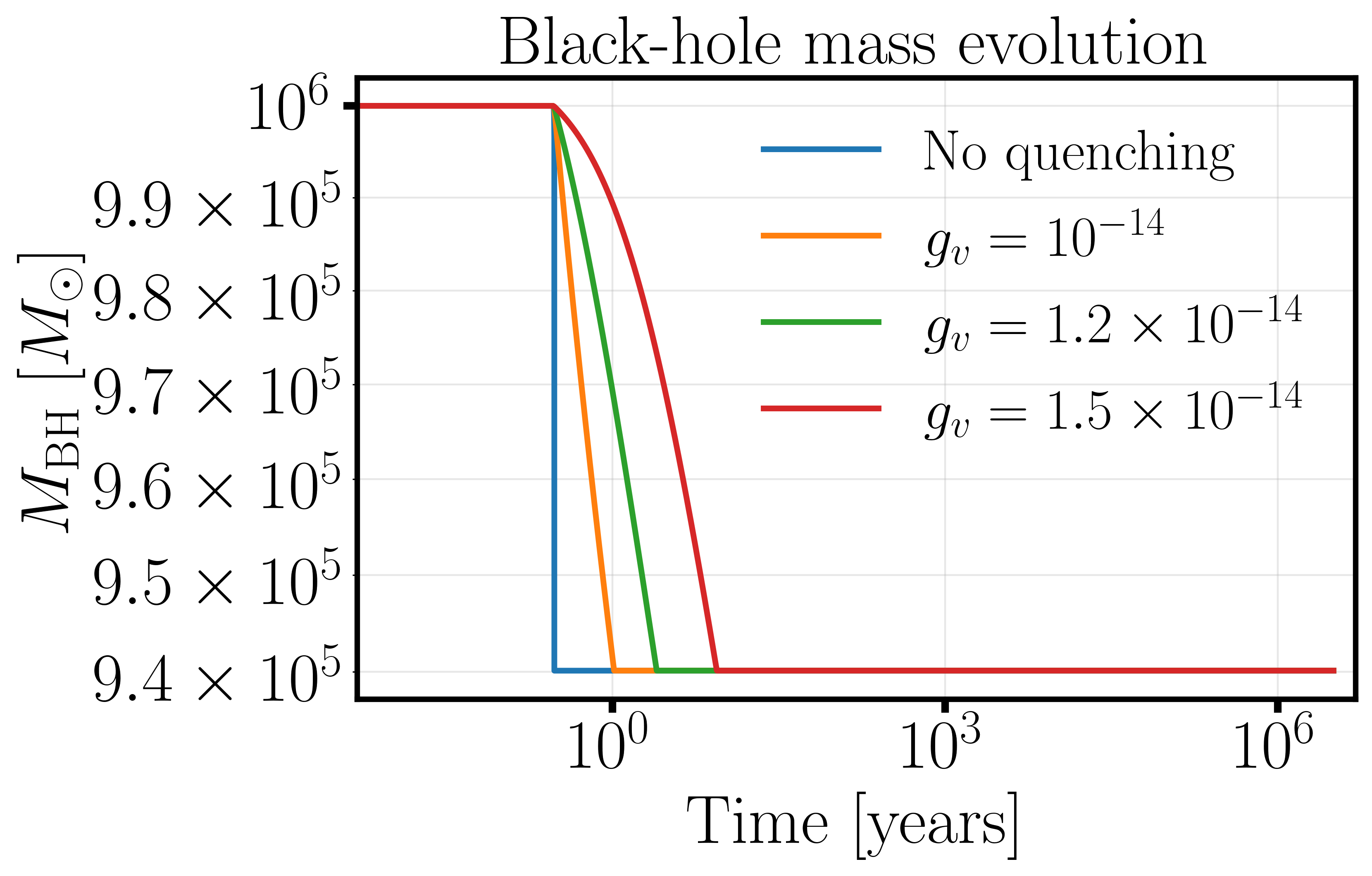}\\
\includegraphics[width = 0.48\linewidth]{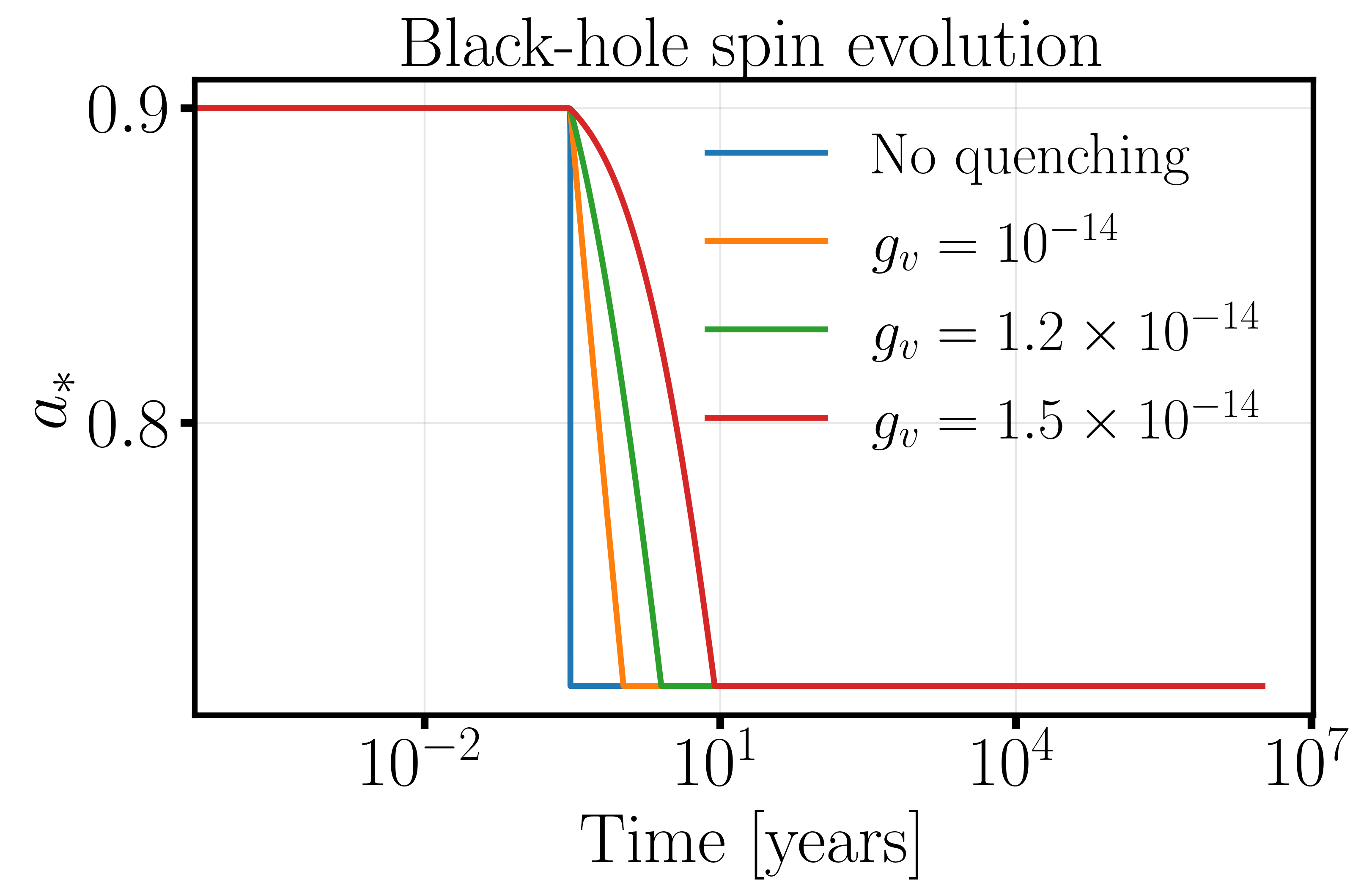}
\caption{Same as Fig.~\ref{fig:sca_qsr_1} but for vector superradiance.}
\label{fig:vec_qsr_1}
\end{figure}

In Fig.~\ref{fig:vec_qsr_1}, we show the evolution of vector cloud mass, black-hole mass, and spin for the cases mentioned above. It is evident from the figure that the behaviour of the cloud mass and the black hole properties are the same with respect to the quenching as that of the scalar case.

\begin{figure}[t]
\centering
\includegraphics[width = 0.48\linewidth]{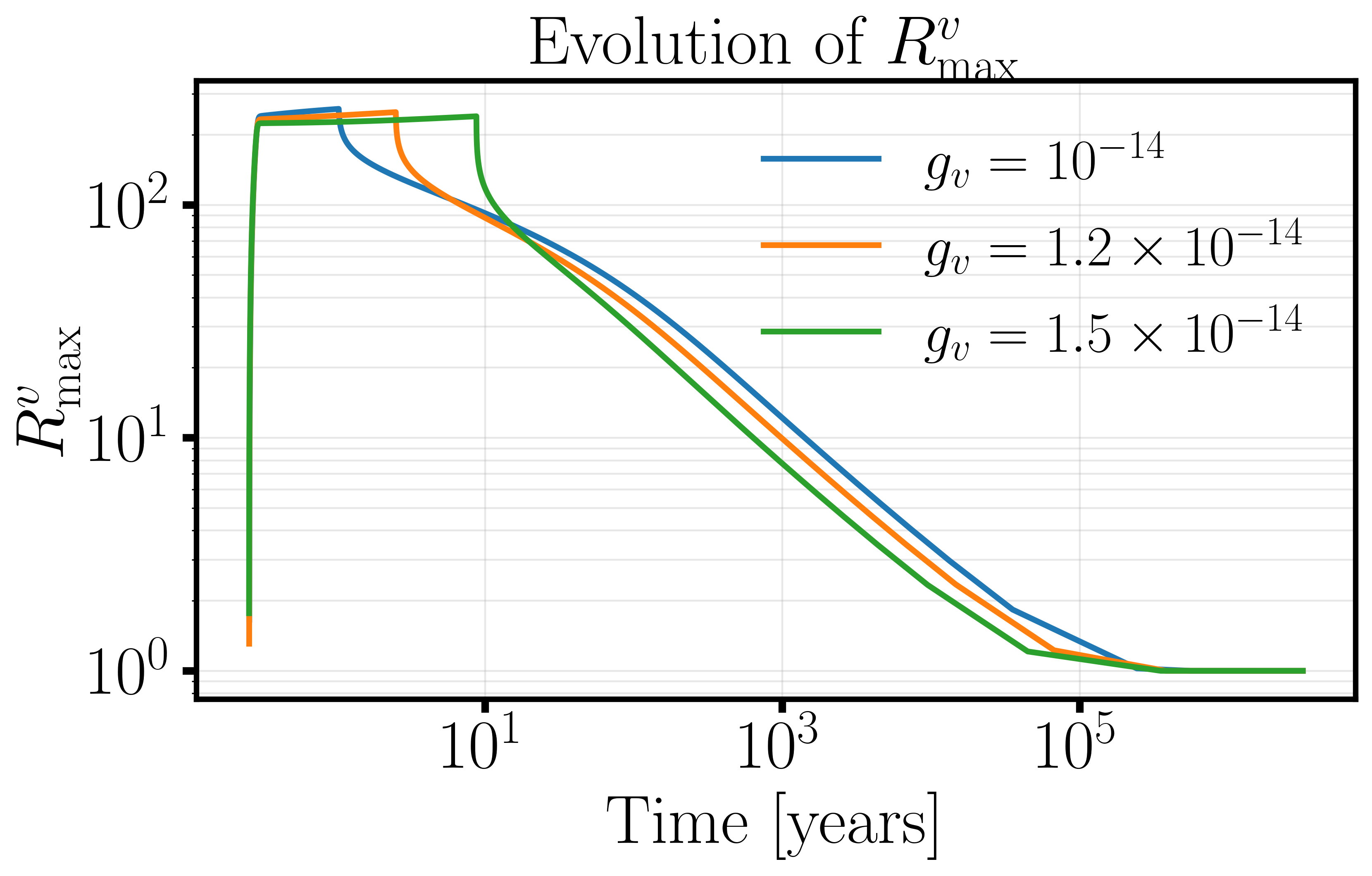}\\
\includegraphics[width = 0.48\linewidth]{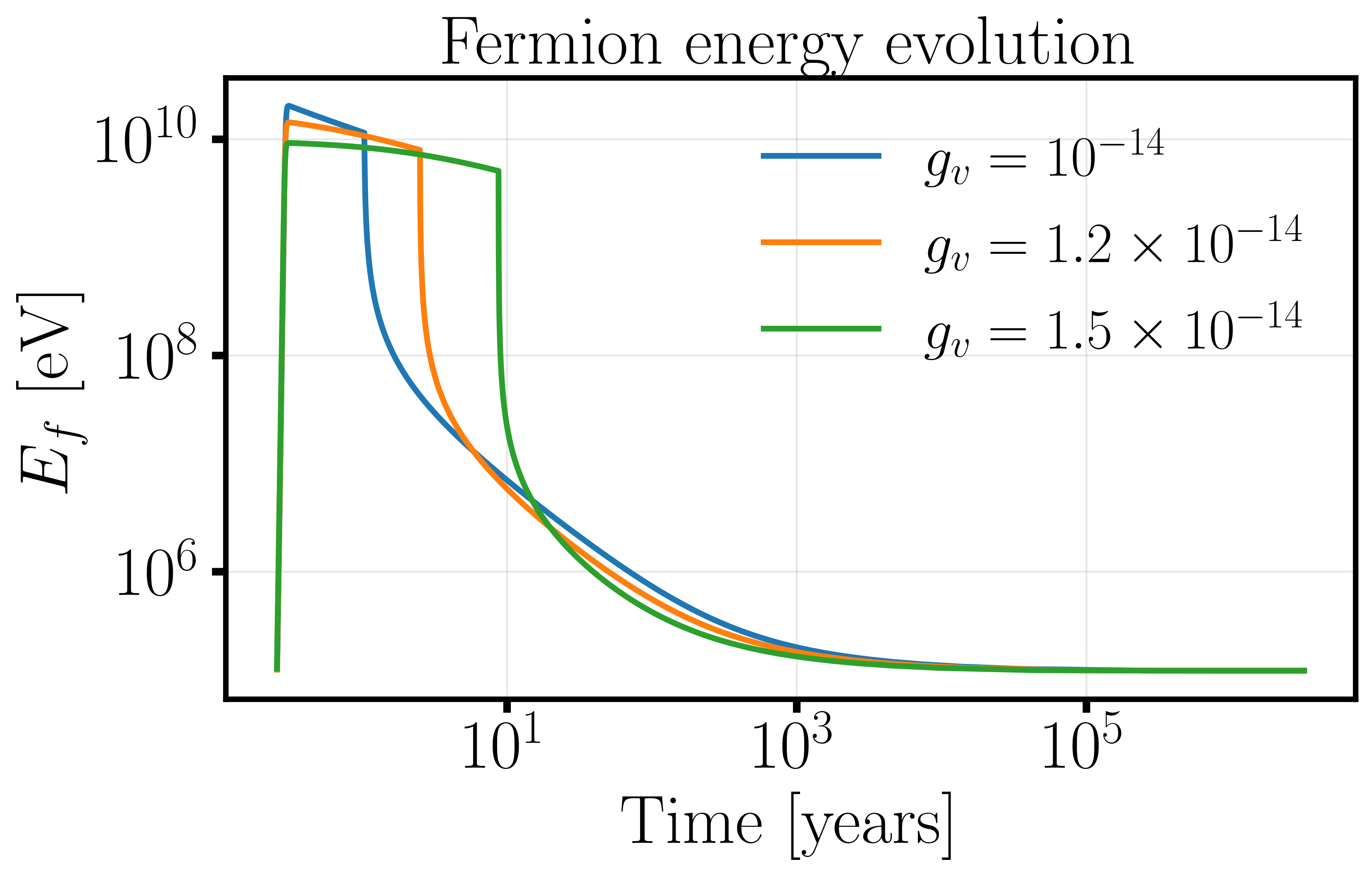}
\includegraphics[width = 0.48\linewidth]{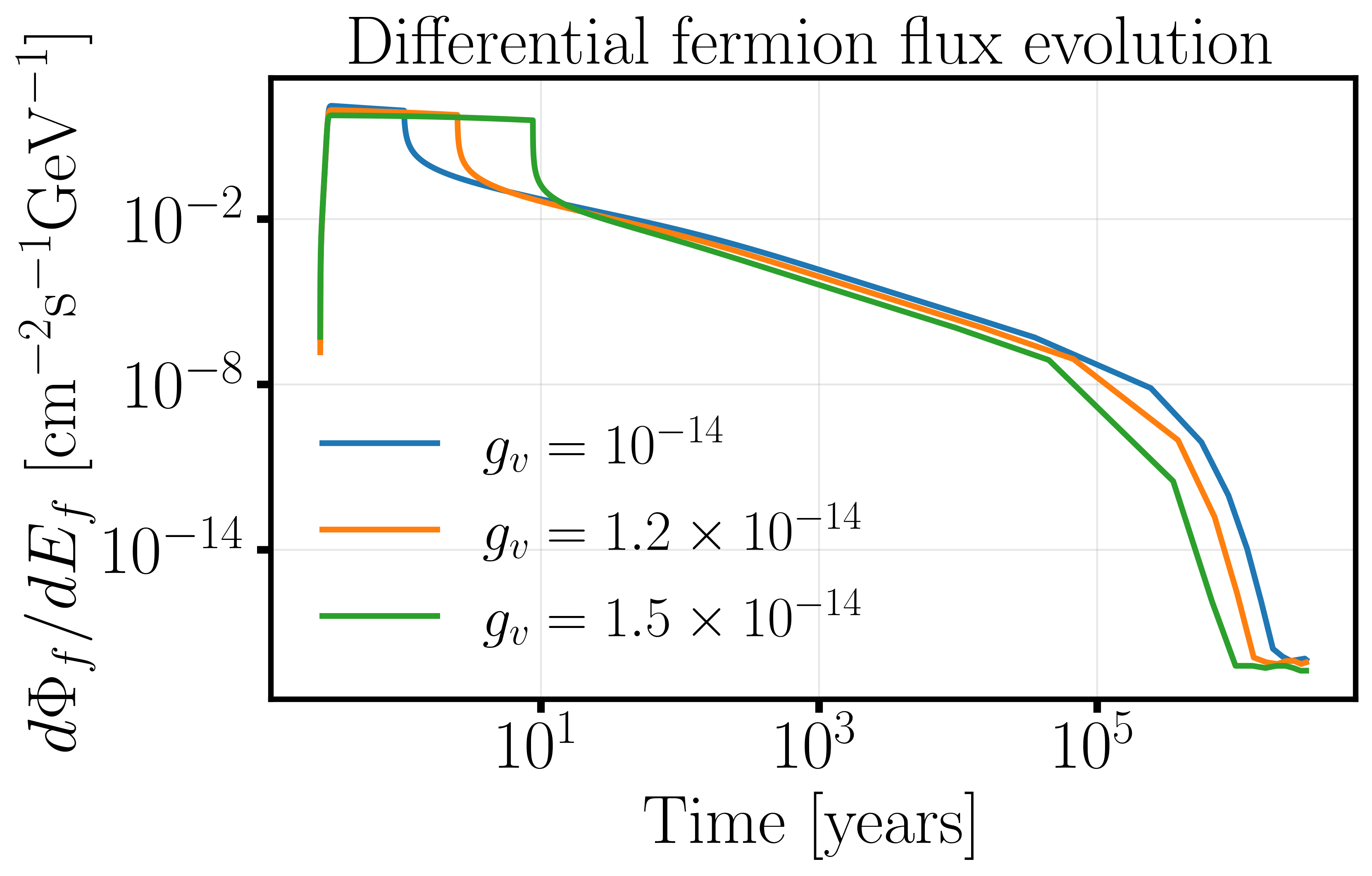}
\caption{Same as Fig.~\ref{fig:sca_qsr_2} but for vector superradiance.}
\label{fig:vec_qsr_2}
\end{figure}

In Fig.~\ref{fig:vec_qsr_2}, we show the effect of the strength of the vector-fermion interaction on \(R_{\max}^v\), fermion energy, and differential fermion flux. Once again we find similar dependence of these quantities on the vector-fermion interaction strength as that of the scalar case.

The durations of the different phases and the peak value of \(R_{\rm max}^v\) for these illustrative benchmarks have been reported in Table~\ref{Tab2}.

\begin{table}[H]
\centering
\begin{tabular}{|c|c|c|c|c|}
\hline
\(g_v\) & \(\tau_{\rm growth}\) [yr] & \(\tau_{\rm balanced}\) [yr] & \(\tau_{\rm depletion}\) [yr] & \(R_{\rm max,peak}^v\) \\ \hline
\(10^{-14}\) & \(0.298335\) & \(0.73911\) & \(7.615\times 10^{5}\) & \(258.26\) \\ \hline
\(1.2\times 10^{-14}\) & \(0.296635\) & \(2.21357\) & \(5.981\times 10^{5}\) & \(250.04\) \\ \hline
\(1.5\times 10^{-14}\) & \(0.294541\) & \(8.45354\) & \(3.506\times 10^{5}\) & \(240.01\) \\ \hline
\end{tabular}
\caption{Same as Tab.~\ref{Tab1} but for vector superradiance}
\label{Tab2}
\end{table}
Although the overall behaviour is similar to the scalar case, there are some quantitative differences. In particular, the peak value of ($R_{\max}^v$) is considerably larger than that obtained for scalar superradiance in the benchmark cases considered here. Furthermore, the depletion phase is significantly shorter in the vector case. This indicates that, for the parameters considered in this study, the vector cloud sustains fermion production over a shorter timescale after the superradiance mechanism has switched off.
\section{Black hole accretion}
\label{sec:acc_sec}
As mentioned at the beginning of this article, the main goal is to explore the dynamical effects of accretion on gravitational atom during queched superradiance. Prograde accretion effectively increase black hole mass and spin, but no direct effects are there on the boson cloud evolution. Therefore, the black hole mass and spin evolution equations become,
\begin{align}
\dot{M}_{\rm BH} &= -\Gamma_{\rm SR}M_c + \dot{M}_{\rm acc}\\
\dot{a}_* &= \dfrac{\Gamma_{\rm SR}M_c}{M_{\rm BH}}\left(2a_* - \dfrac{1}{\alpha_g}\right) +\dot{a}_{*,\rm acc}, 
\end{align}
where the first terms in the right hand side of the evolution equations are due to superradiance and the second term is due to the accretion contribution. 

In this study, we make a simplifying assumption and consider a thin, radiatively efficient, equatorial prograde accretion disk which is aligned with the spin of the black hole. Hence, the mass and the spin accretion rates can be expressed as~\cite{Page:1974he},
\begin{align}
\dot{M}_{\rm acc} &= \dfrac{E_{\rm ISCO}}{1-E_{\rm ISCO}}(\lambda_{\rm Edd}L_{\rm Edd}),\\
\dot{a}_{*,\rm acc} &= \dfrac{\lambda_{\rm Edd}L_{\rm Edd}}{M_{\rm BH}(1-E_{\rm ISCO})}(l_{\rm ISCO} - 2a_*E_{\rm ISCO}),\\
\end{align}
with the Eddington luminosity,
\begin{align}
L_{\rm Edd} = \dfrac{4\pi G M_{\rm BH} m_p}{\sigma_T},
\end{align}
where $m_p$ is the mass of the proton and $\sigma_T$ is the Thomson scattering cross-section. In the above expression ISCO corresponds to the inner-most stable circular orbit and the radius $r_{\rm ISCO}$ can be expressed as~\cite{Bardeen:1970zz},
\begin{align}
r_{\rm ISCO} = r_g x_{\rm ISCO},
\end{align}
with
\begin{align}
x_{\rm ISCO} &= 3 + z_2 - \sqrt{(3-z_1)(3+z_1+2z_2)},\\
z_1 =& 1 + (1-a_*^2)^{1/3}\left[(1+a_*)^{1/3} + (1-a_*)^{1/3}\right],\\
z_2 =& \sqrt{3a_*^2 + z_1^2}.
\end{align}
Finally the quantities $E_{\rm ISCO}$ and $l_{\rm ISCO}$ denotes the dimensionless energy and angular momentum of matter (within the accretion disk) at ISCO. The quantities are given in terms of $x_{\rm ISCO}$ as~\cite{Bardeen:1970zz},
\begin{align}
E_{\rm ISCO} &= \dfrac{x_{\rm ISCO}^{3/2} - 2x_{\rm ISCO}^{1/2} + a_*}{x_{\rm ISCO}^{3/4}\sqrt{x_{\rm ISCO}^{3/2} - 3x_{\rm ISCO}^{1/2} + 2a_*}},\\
l_{\rm ISCO} &= \dfrac{x_{\rm ISCO}^2 - 2a_*x^{1/2} + a_*^2}{x_{\rm ISCO}^{3/4}\sqrt{x_{\rm ISCO}^{3/2} - 3x_{\rm ISCO}^{1/2} + 2a_*}},
\end{align}
and $\lambda_{\rm Edd}$ is the Eddington ratio which parametrises the accretion luminosity relative to the Eddington luminosity and characterises the accretion rate of the black hole.

\section{Results}
\label{sec:res}
In this section, we discuss the effects of accretion on scalar- and vector-mediated quenched superradiance. We term this mechanism accretion-modified quenched superradiance (AmQSr). We consider three different accretion scenarios, corresponding to Eddington ratios of \(\lambda_{\rm Edd} = 0.1\), \(0.5\), and \(0.99\).

Most interestingly, we find that, in addition to the three conventional phases of quenched superradiance, namely the growth phase, the balanced phase, and the depletion phase, a new quasi-steady phase may emerge due to the interplay between superradiance and accretion.

The evolution proceeds as follows. Similar to the conventional quenched superradiance scenario, we initially observe the growth of the boson cloud. Subsequently, the rate of energy injection through superradiance and the rate of energy extraction through fermionic production become equal, leading to the balanced phase. Eventually, superradiance ceases as the black-hole spin drops below the critical value required for superradiance, marking the onset of the depletion phase.

However, in the presence of accretion, the evolution can become more interesting. Following the depletion phase, accretion can gradually spin up the black hole, potentially pushing it above the superradiance threshold once again. This reactivates superradiance, which subsequently reduces the black-hole spin. The resulting interplay can lead to a repeating cycle in which superradiance spins the black hole down, while accretion spins it up again. This behaviour gives rise to the additional quasi-steady phase mentioned above.

It is important to note that the system involves several distinct dynamical timescales. In particular, resolving the activation and deactivation of superradiance within this quasi-steady phase requires a numerical timestep of the order of \(10\)--\(100\) seconds for the benchmark cases studied here. This requirement arises from the rapid transitions between the active and inactive superradiance regimes. Consequently, evolving the entire system numerically over astrophysical timescales becomes computationally extremely expensive.

To address this challenge, we adopt a two-step approach. First, we numerically evolve the system up to timescales of hunderds to thousands of years. We then extract the secular evolution rates of the different dynamical quantities. We find that these rates remain remarkably stable over the simulated timescales, allowing us to construct semi-analytical estimates of the subsequent evolution over astrophysical timescales.

In the remainder of this section, we demonstrate our results using two benchmark scenarios: \((M_{\rm BH,0},~a_{*,0},~m_{\phi}) = (10^{6}M_{\odot},~0.9,~3\times 10^{-17}\text{~eV})\) with \(g_s = 10^{-8}\) for the scalar case, and \((M_{\rm BH,0},~a_{*,0},~m_A) = (10^{6}M_{\odot},~0.9,~3\times 10^{-17}\text{~eV})\) with \(g_v = 10^{-14}\) for the vector case. We illustrate their evolution through representative plots.
\subsection{Effects on the gravitational atom}
At first, we discuss the effects of AmQSr on the properties of the gravitational atom, i.e., the cloud mass and the black-hole mass and spin.

\begin{figure}[t]
\centering
\includegraphics[width = 0.48\linewidth]{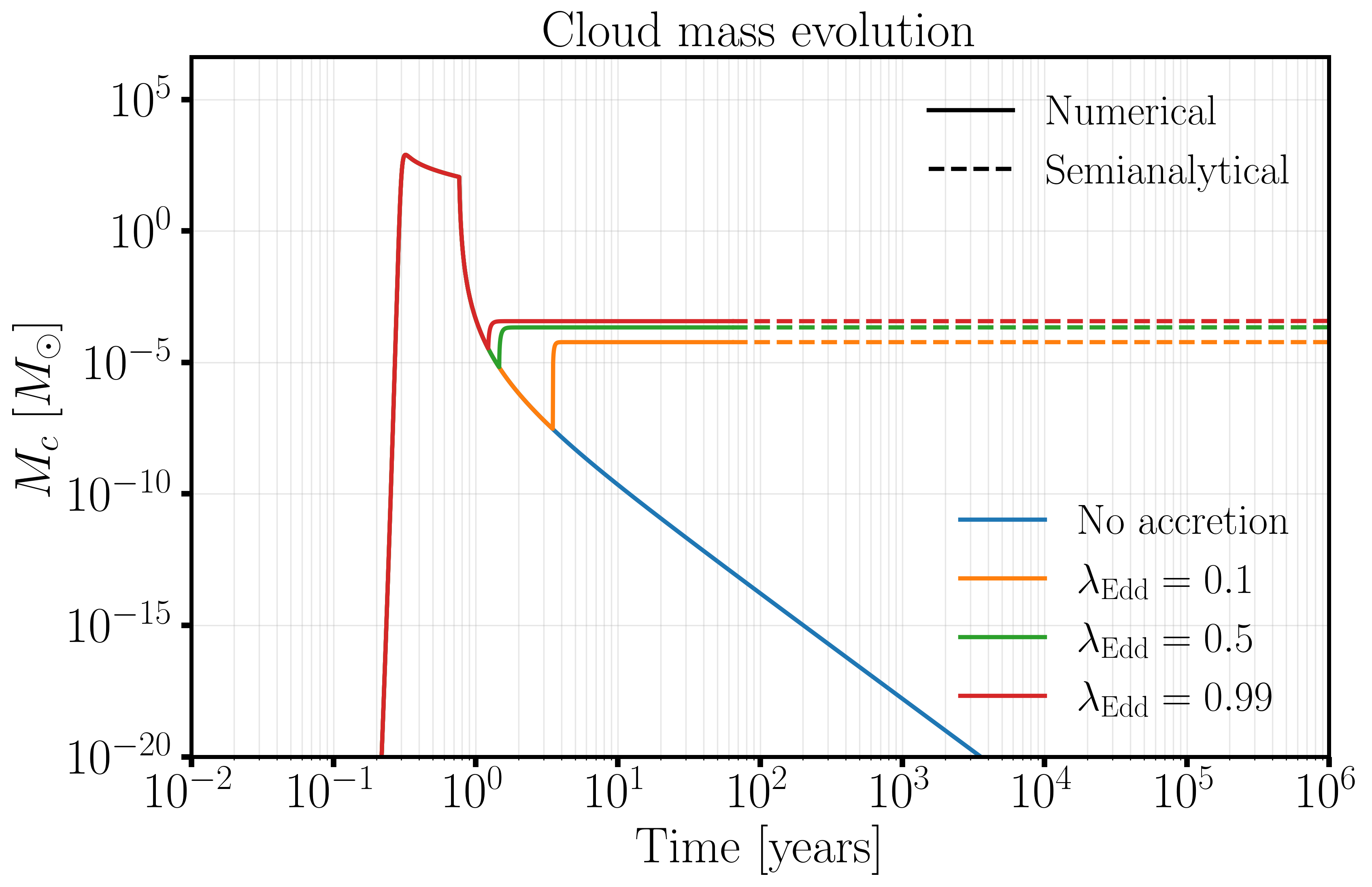}\\
\includegraphics[width = 0.48\linewidth]{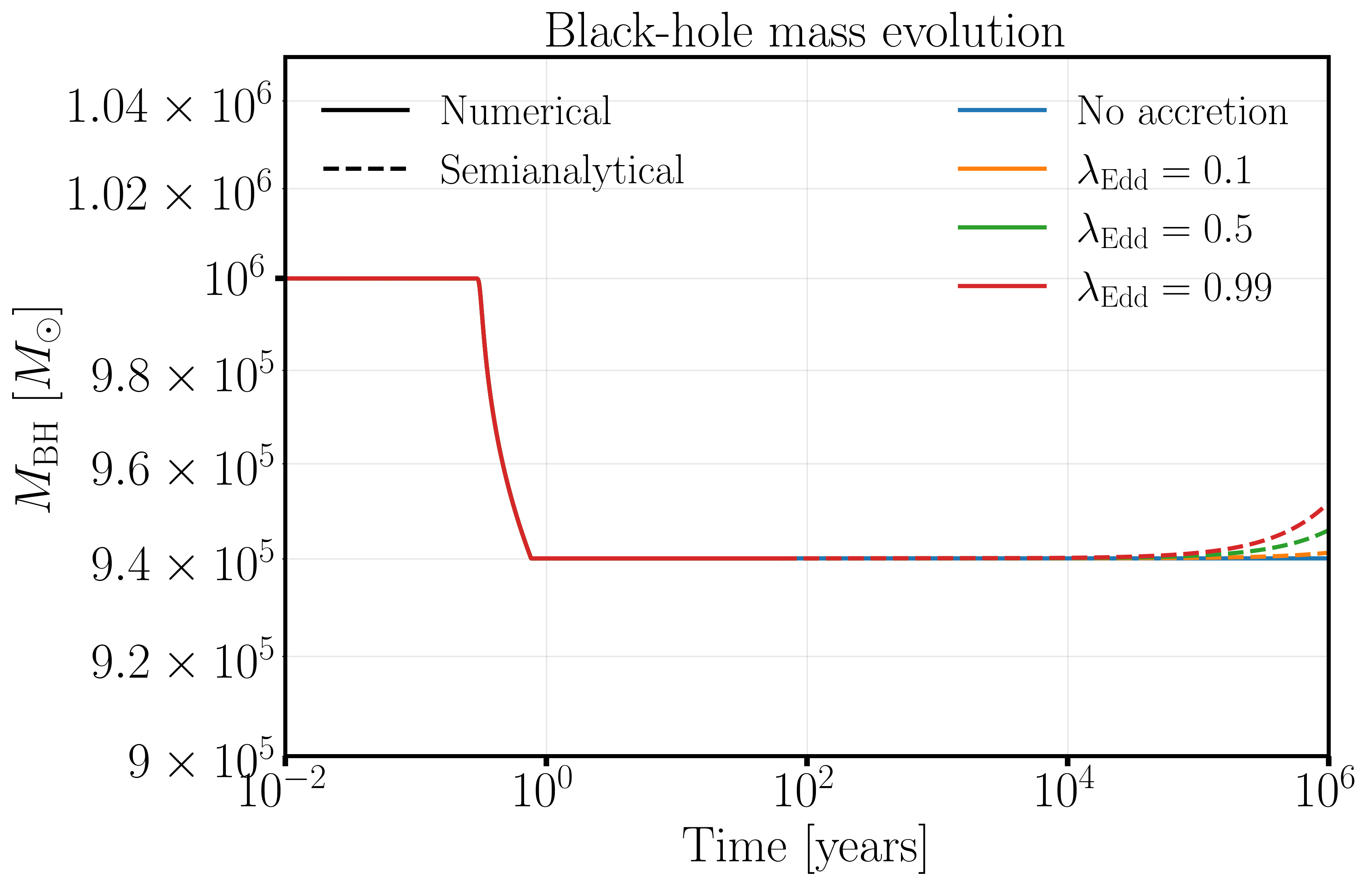}
\includegraphics[width = 0.48\linewidth]{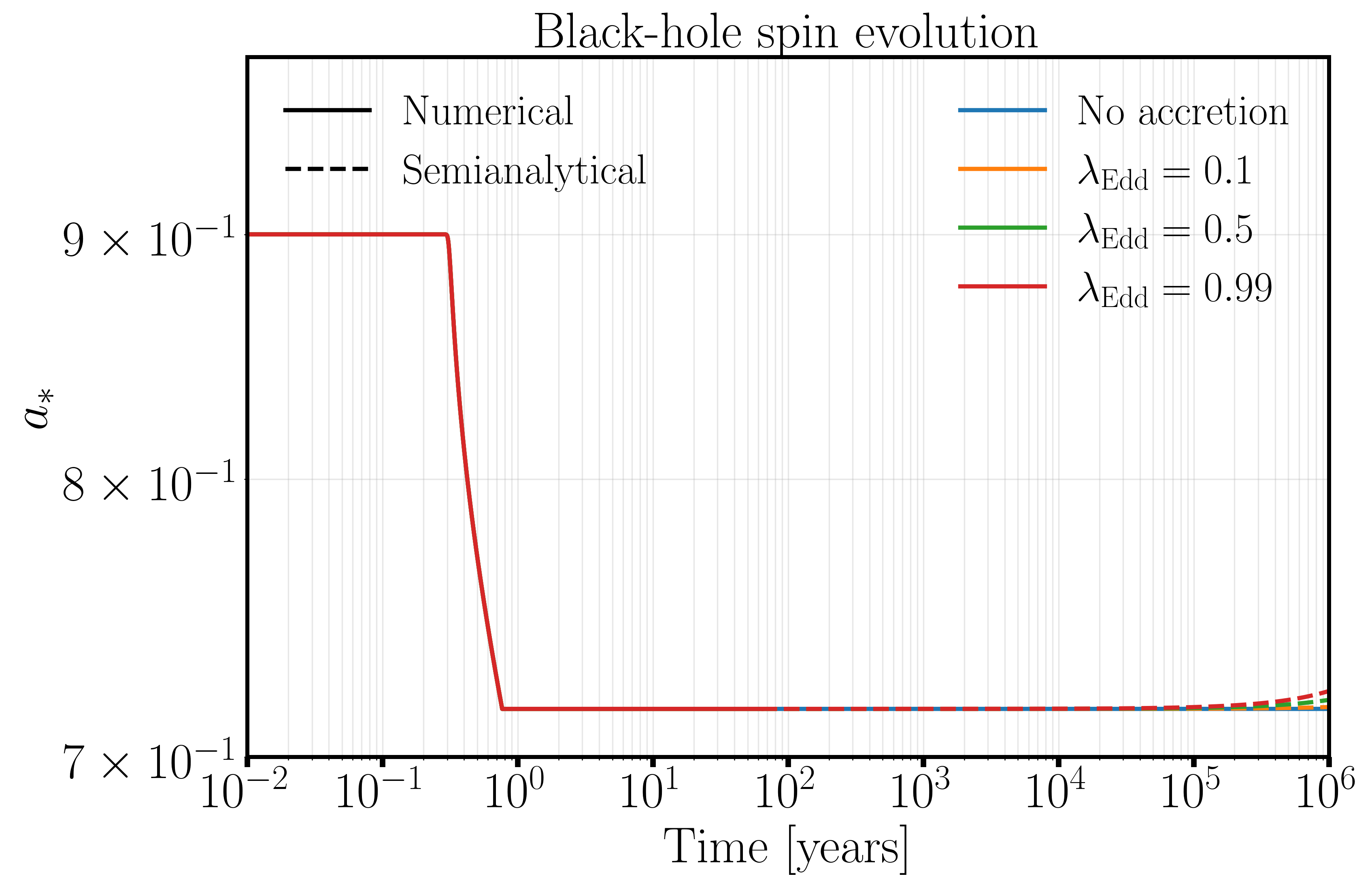}
\caption{Evolution of the scalar cloud mass (top), black-hole mass (bottom-left), and spin (bottom-right) in the presence and absence of accretion. The solid lines denote numerical results, whereas the dashed lines correspond to the semi-analytical extensions.}
\label{fig:sac_amqsr_1}
\end{figure}

\begin{figure}[t]
\centering
\includegraphics[width = 0.48\linewidth]{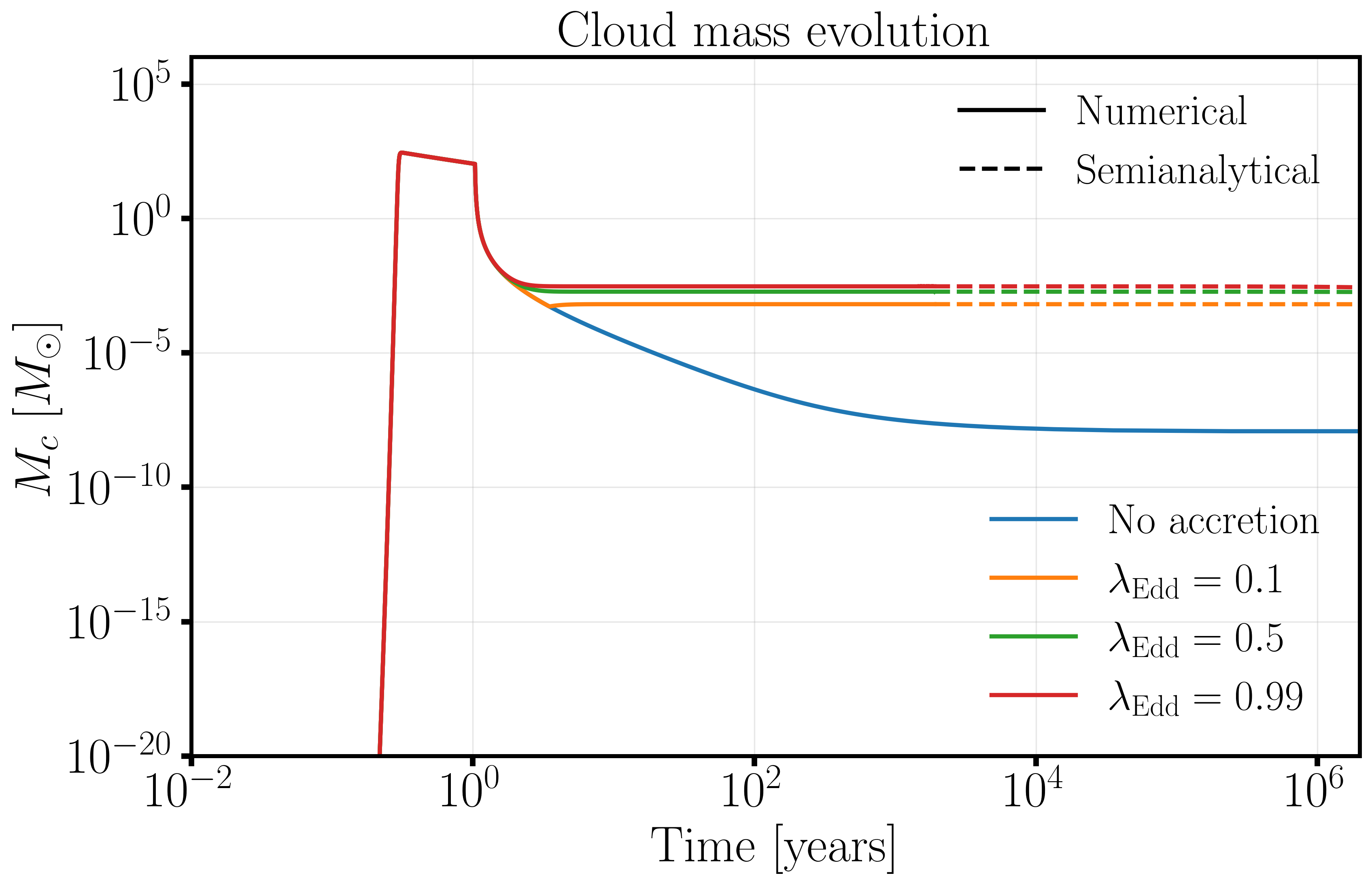}\\
\includegraphics[width = 0.48\linewidth]{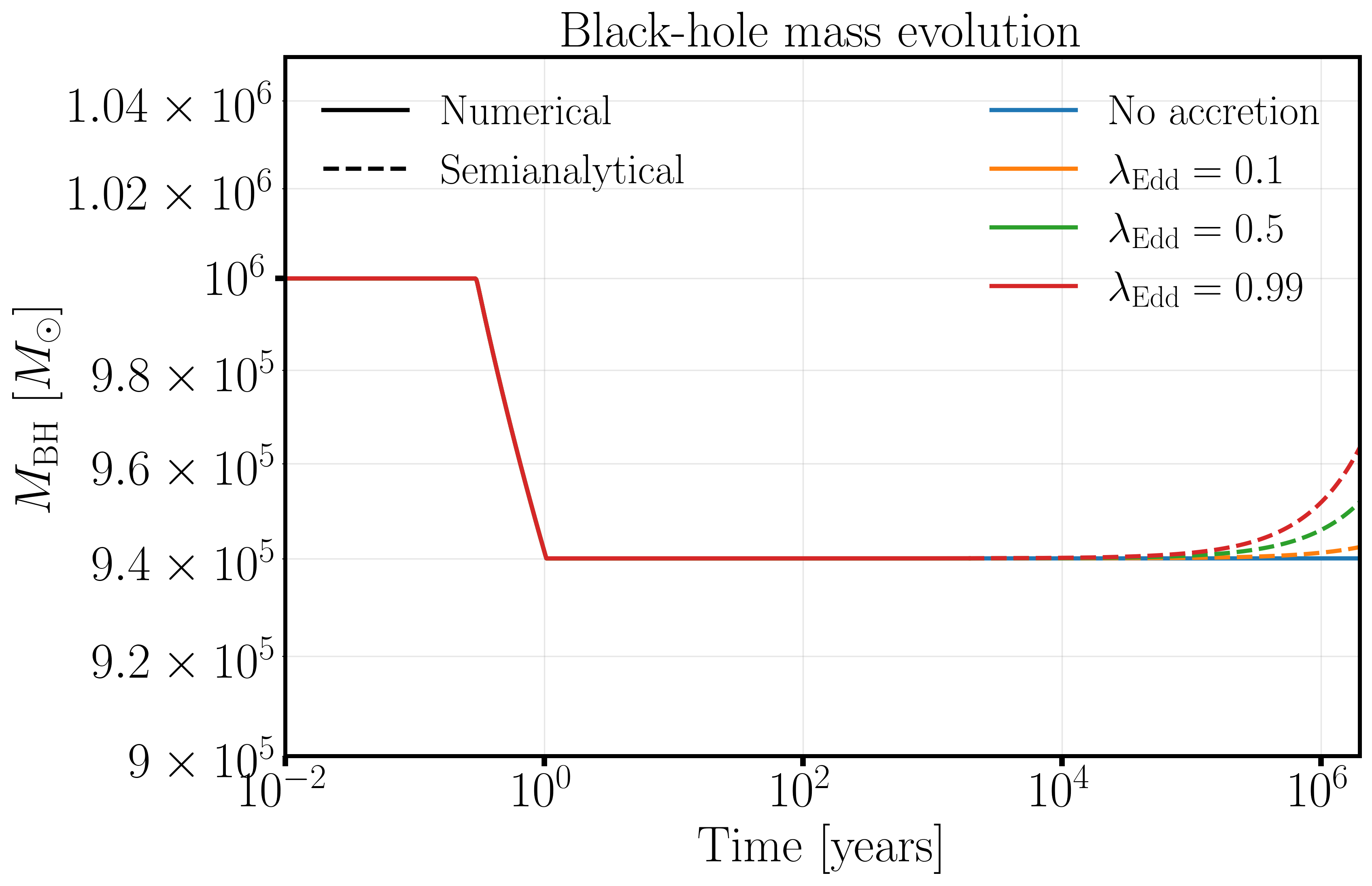}
\includegraphics[width = 0.48\linewidth]{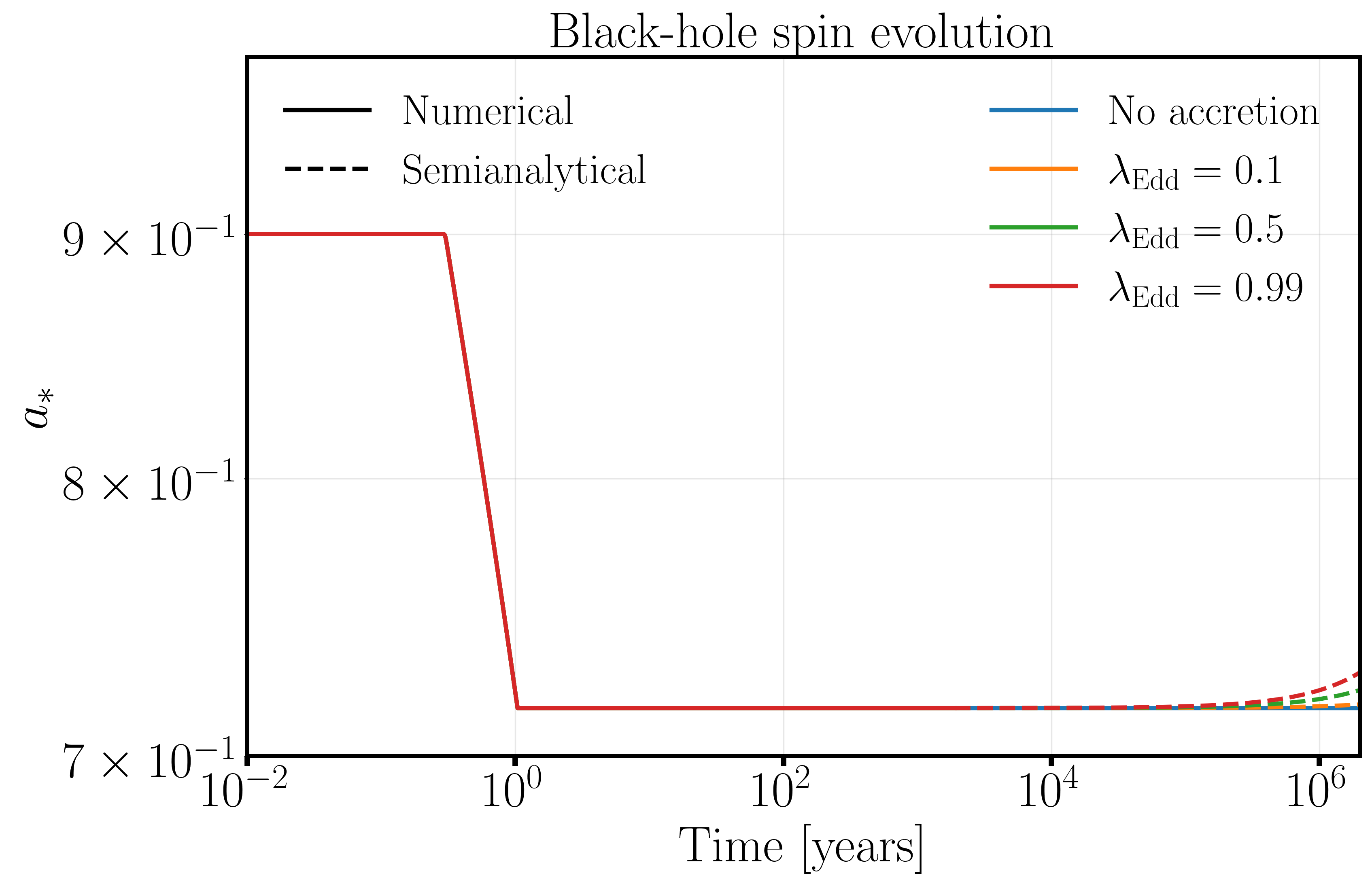}
\caption{Same as Fig.~\ref{fig:sac_amqsr_1}, but for vector AmQSr.}
\label{fig:vec_amqsr_1}
\end{figure}

In Figs.~\ref{fig:sac_amqsr_1} and \ref{fig:vec_amqsr_1}, we show the evolution of the boson cloud mass, black-hole mass, and spin due to AmQSr, along with their deviation from conventional quenched superradiance. In both the vector and scalar cases, we find that, irrespective of the accretion rate, the durations of the growth and balanced phases remain nearly the same. However, the scenario changes during the depletion phase: depletion begins in all cases, but for the non-accreting case, it continues, whereas for the AmQSr cases, accretion drives the system towards the quasi-steady regime. Stronger accretion, i.e., larger values of \(\lambda_{\rm Edd}\), leads to an earlier onset of the quasi-steady phase. For AmQSr, the duration between the onset of the depletion phase and the onset of the quasi-steady phase is termed \(\tau_{\rm depletion}\), and the extracted values are shown in Table~\ref{tab:depletion_duration}.

\begin{table}[H]
\centering
\begin{tabular}{|c|c|c|c|}
\hline
 & \(\lambda_{\rm Edd}=0.1\) & \(\lambda_{\rm Edd}=0.5\) & \(\lambda_{\rm Edd}=0.99\) \\
\hline
Scalar & \(2.717\) & \(0.6965\) & \(0.4592\) \\
\hline
Vector & \(2.841\) & \(0.7664\) & \(0.5439\) \\
\hline
\end{tabular}
\caption{Duration of the depletion phase, \(\tau_{\rm depletion}\), in years for different Eddington ratios.}
\label{tab:depletion_duration}
\end{table}

As mentioned before, for the AmQSr cases, we have evolved the systems up to the solid lines, which show that, within this duration, the cloud mass, black-hole mass, and spin remain relatively stable. However, we have extracted the secular rates (see Tabs.~\ref{tab:sca_estimates}, \ref{tab:vec_estimates}) and extrapolated them to construct the semi-analytical extension curves. It can be seen from the evolution of the black-hole mass and spin that the abrupt dip during the growth phase is the same irrespective of the accretion rate. However, the semi-analytically obtained growth rates differ, which is expected because, over longer timescales, higher accretion rates would lead to larger accumulations of black-hole mass and spin.
\subsection{Effects on the quenching}
\begin{figure}[t]
\centering
\includegraphics[width = 0.48\linewidth]{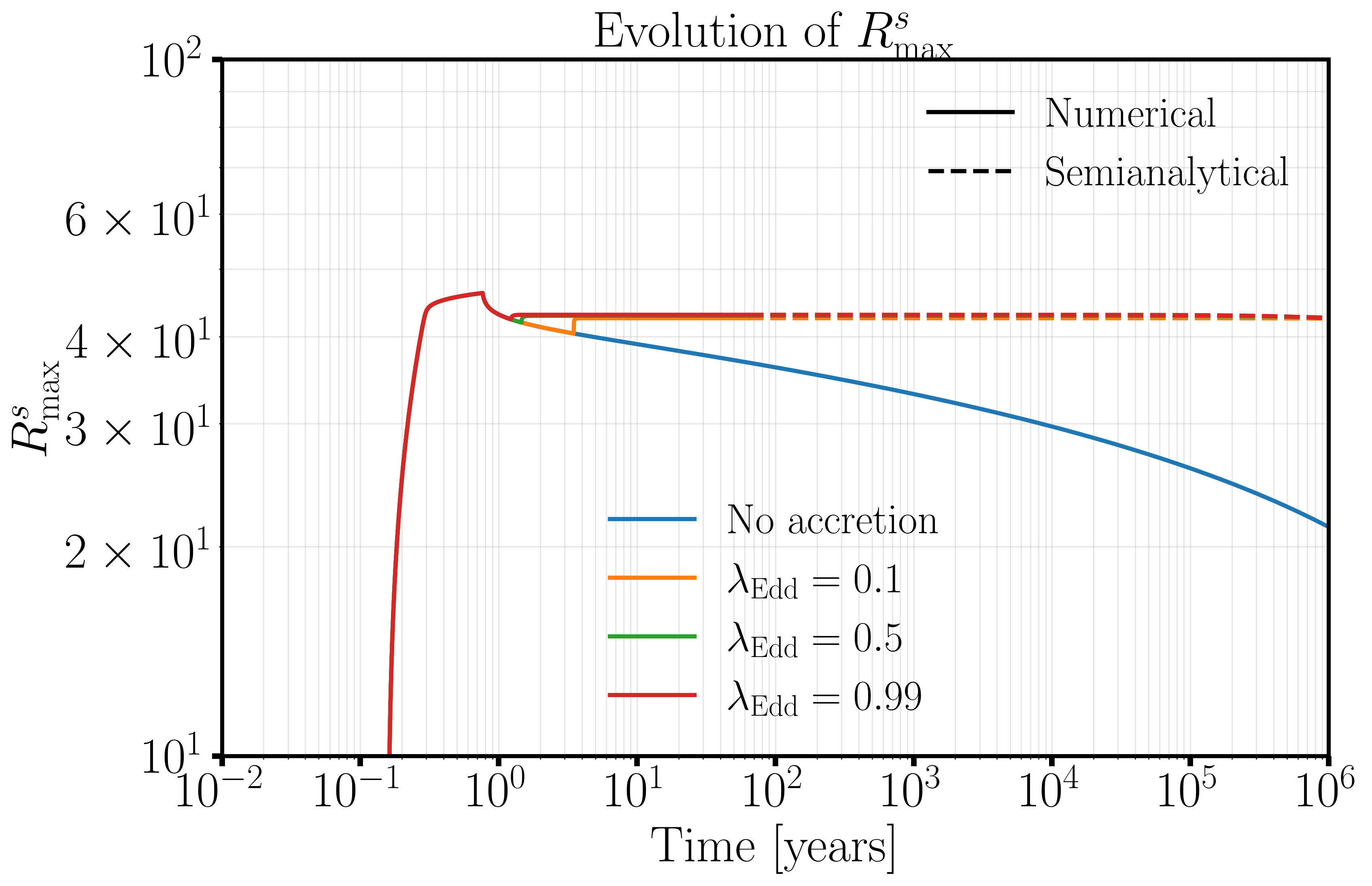}\\
\includegraphics[width = 0.48\linewidth]{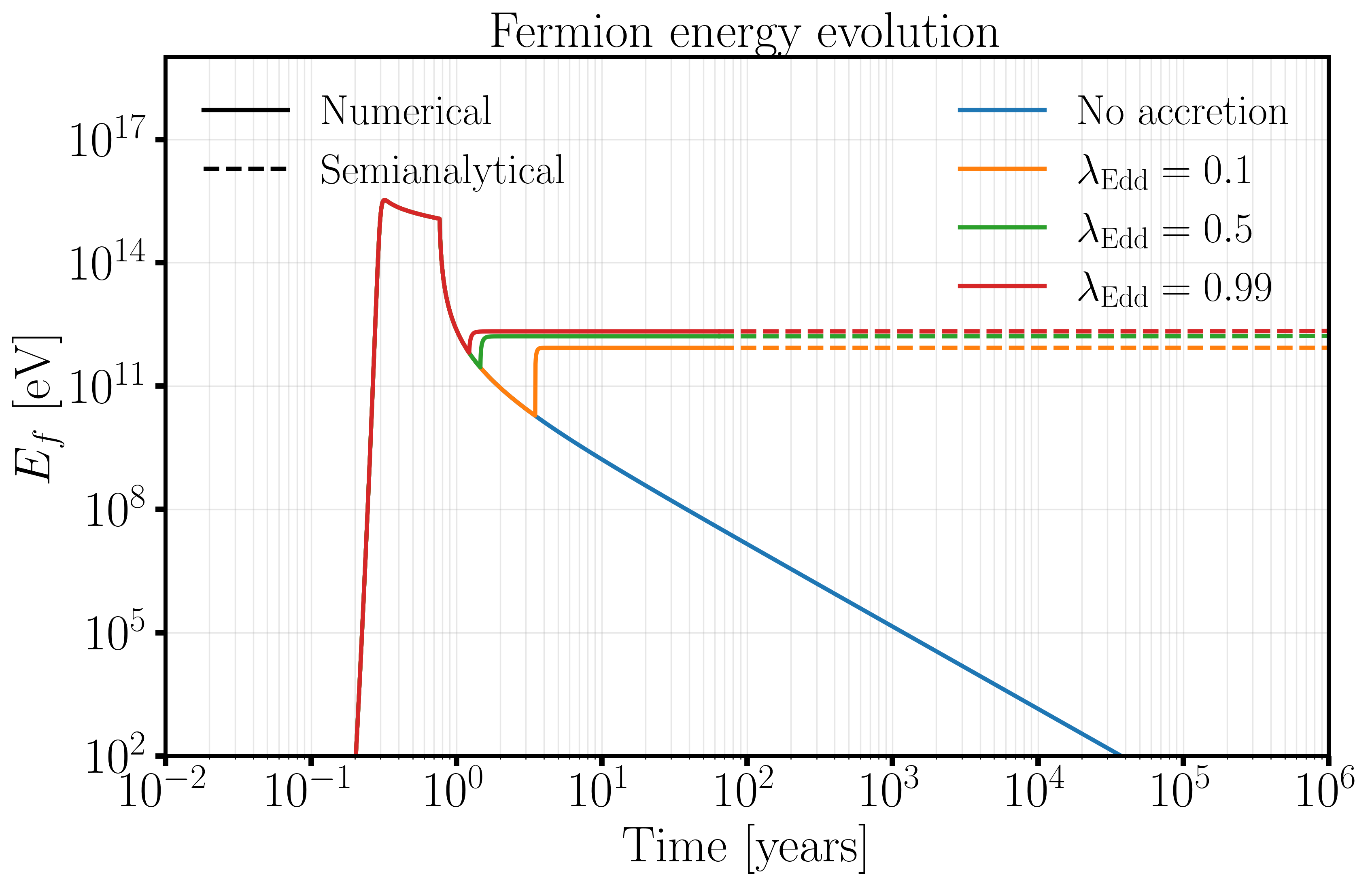}
\includegraphics[width = 0.48\linewidth]{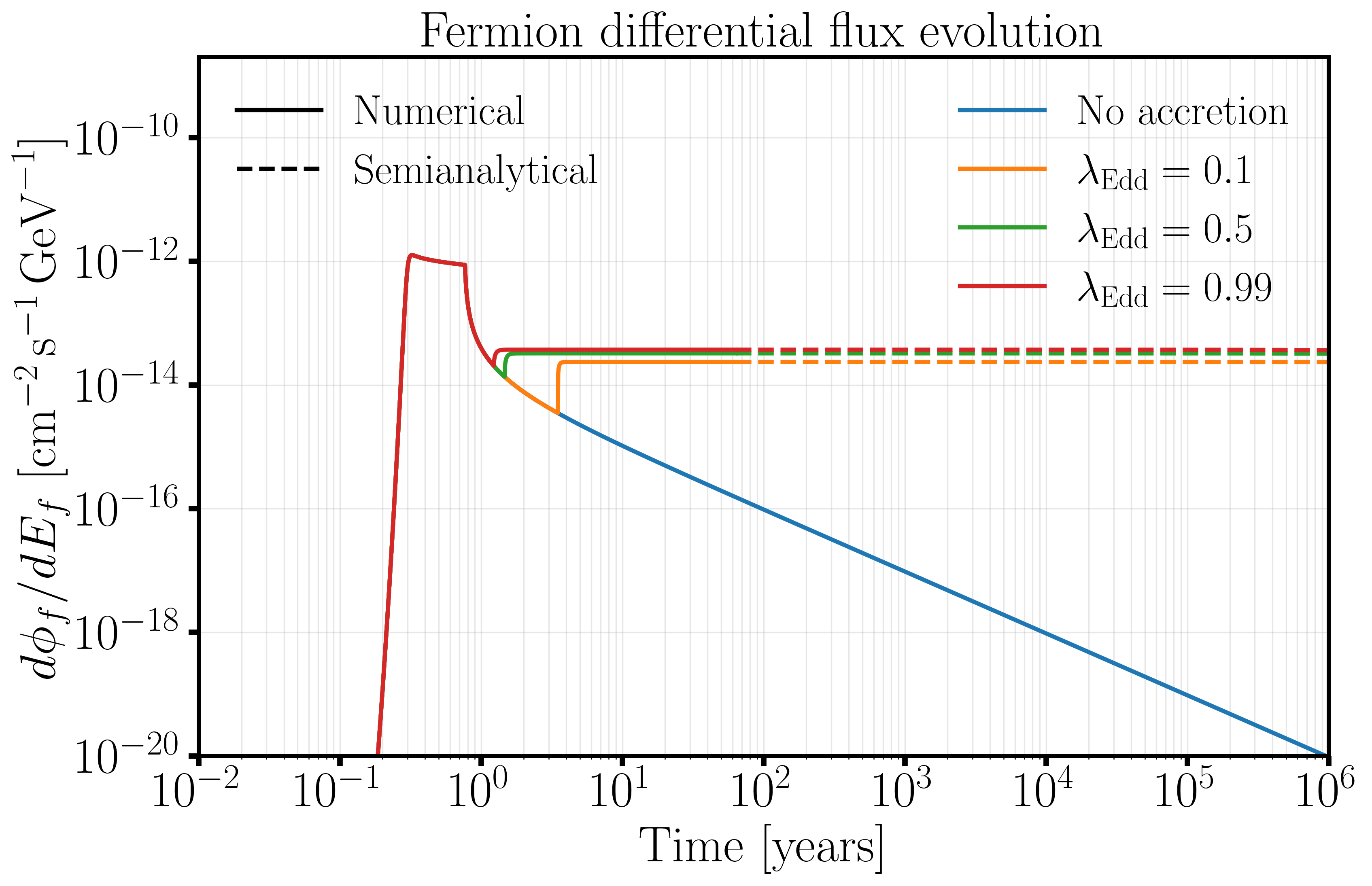}
\caption{Evolution of $R_{\rm max}^s$ (top), fermion energy (bottom-left) and differential fermion flux (bottom-right) in presence and absence of accretion for scalar AmQSr. The solid lines denote numerical results whereas the dashed lines correspond to the semi-analytical extensions.}
\label{fig:sac_amqsr_2}
\end{figure}

\begin{figure}[t]
\centering
\includegraphics[width = 0.48\linewidth]{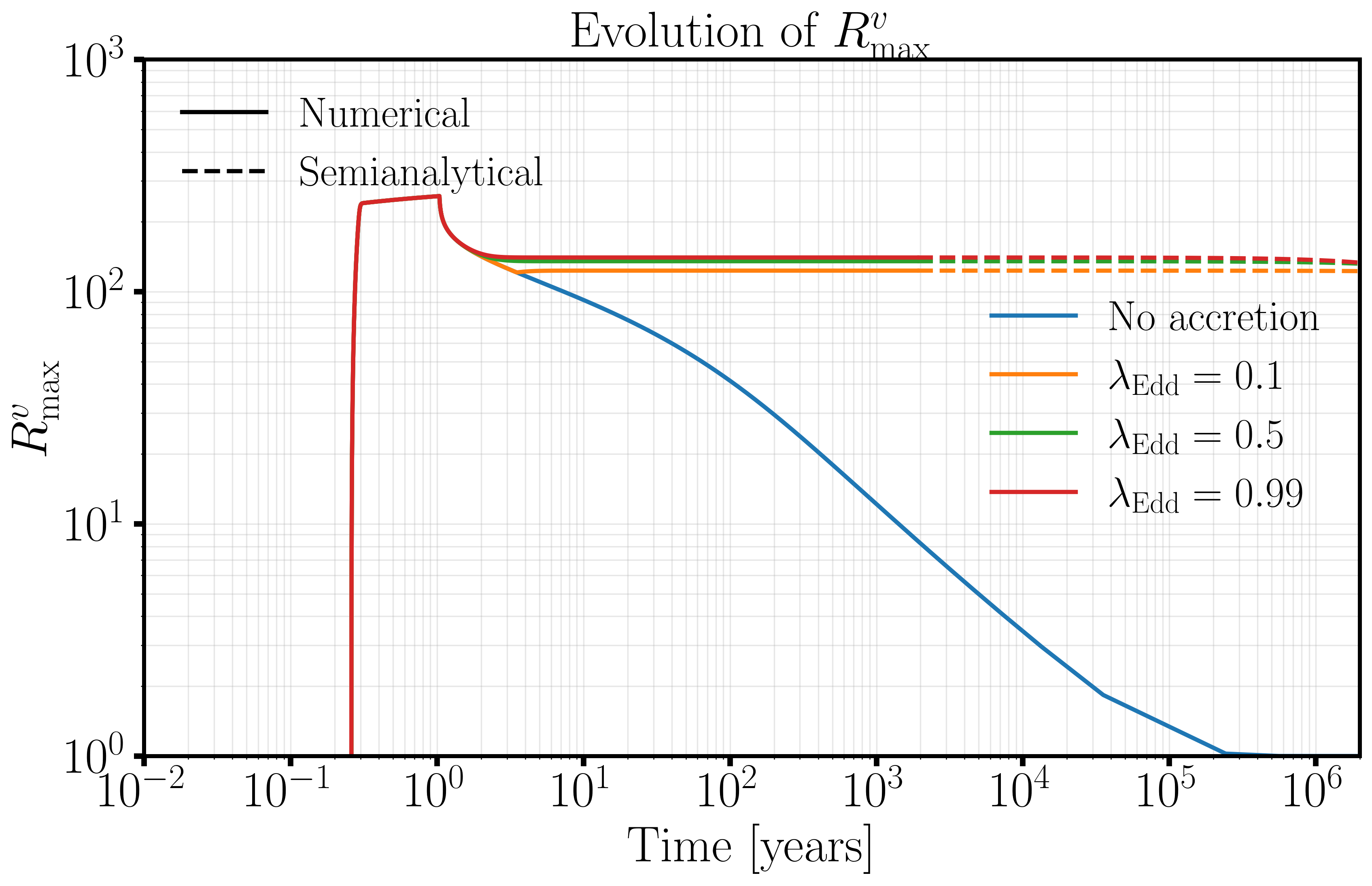}\\
\includegraphics[width = 0.48\linewidth]{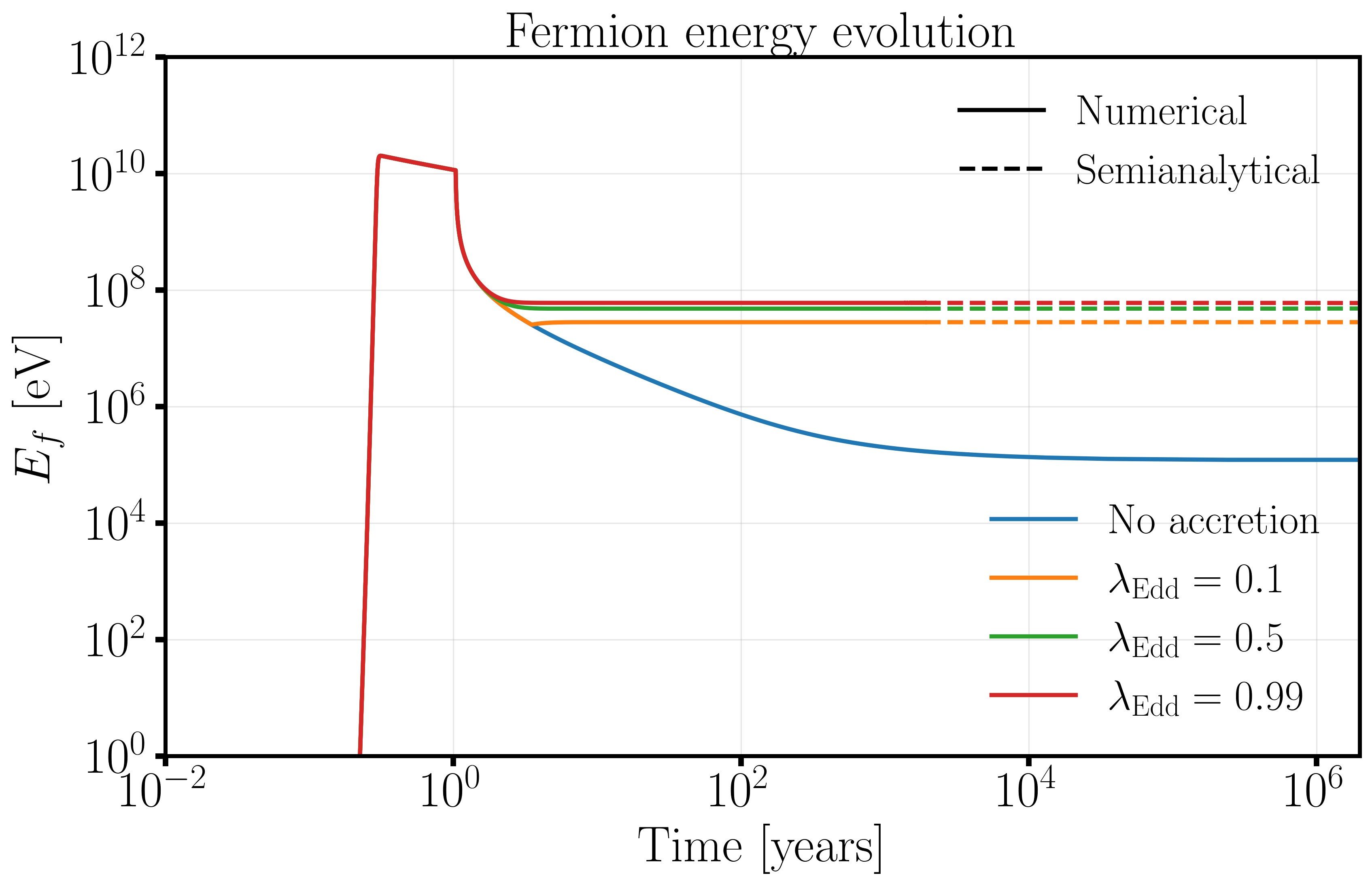}
\includegraphics[width = 0.48\linewidth]{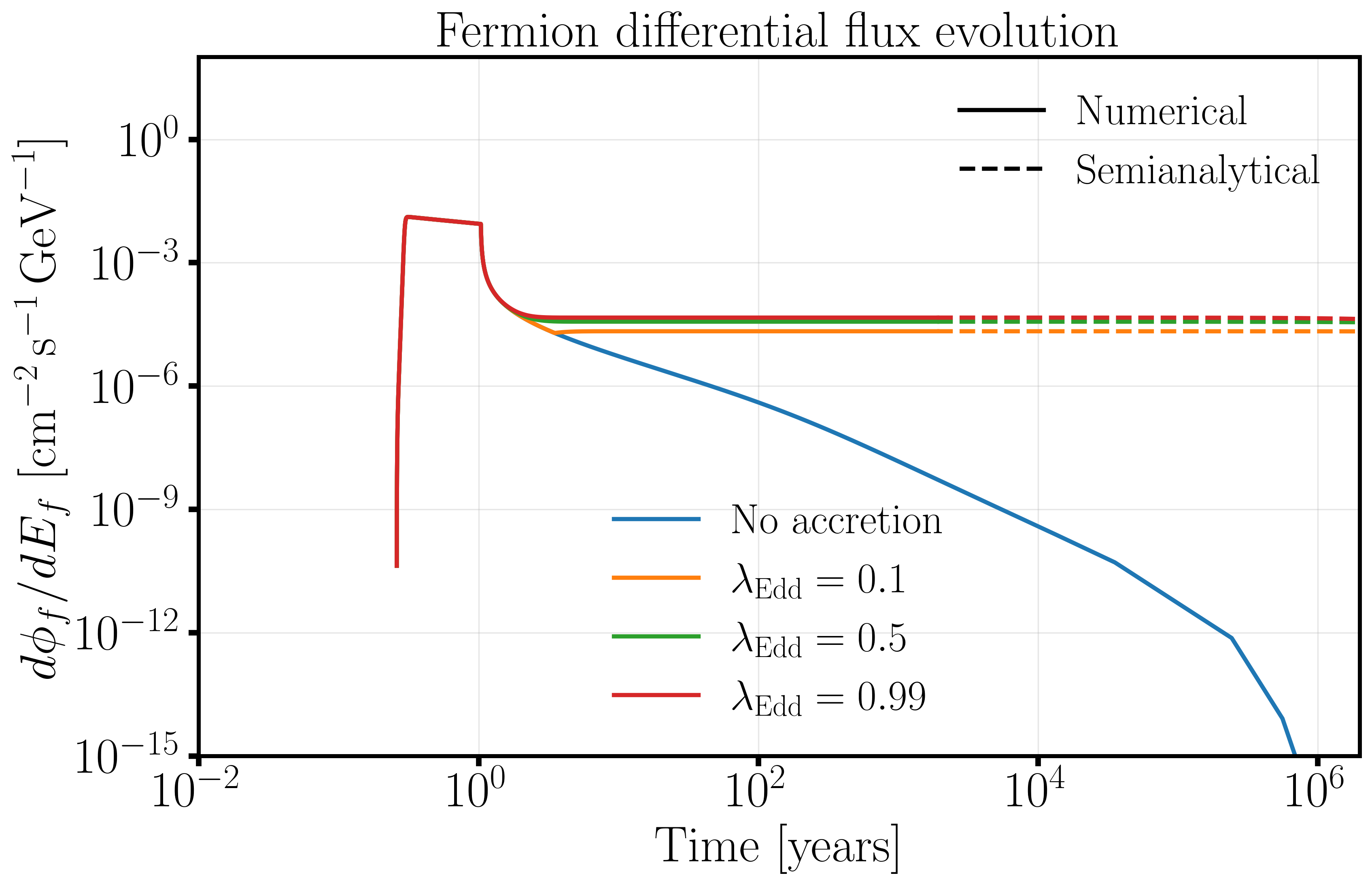}
\caption{Same as Fig.~\ref{fig:sac_amqsr_2} but for vector AmQSr.}
\label{fig:vec_amqsr_2}
\end{figure}

In Figs.~\ref{fig:sac_amqsr_2} and \ref{fig:vec_amqsr_2}, we present the evolution of the quantities associated with quenched superradiance for the reference scalar and vector cases, respectively. Specifically, we show the evolution of the maximum radius of the fermion-production region, \(R_{\max}\), the fermion energy, and the differential fermion flux.

For the scalar case, we find that, in the absence of accretion, these quantities undergo a continuous decrease during the depletion phase. In the presence of accretion, however, although the depletion initially proceeds in a similar manner, the subsequent evolution is markedly different. After some time, the quantities begin to increase and eventually settle to approximately constant values, indicating the emergence of the quasi-steady phase.

The only notable difference between the scalar and vector cases is that, in the scalar case, the quantities exhibit a jump between the onset of the depletion phase and the quasi-steady phase, whereas, in the vector case, the transition is more continuous. Apart from this difference, the overall qualitative behaviour remains similar in both scenarios.

This is an interesting outcome of our study and has important observational implications. In the conventional quenched superradiance scenario, the balanced phase can be relatively short-lived, and the dominant contribution to the fermion energy and differential fermion flux occurs during this phase. Consequently, to a distant observer, the fermion emission may appear as a short-lived burst. However, the inclusion of accretion significantly modifies this picture. The interplay between accretion and superradiance can sustain fermion production, leading to a quasi-steady stream of fermions with appreciable energies and differential fluxes. This sustained emission could provide a more favourable opportunity for the detection of fermions produced through quenched superradiance.
\subsection{Late-time secular rates}
We present the late-time secular evolution rates of the various dynamical quantities in Tabs.~\ref{tab:sca_estimates} and \ref{tab:vec_estimates}, for the scalar- and vector-mediated scenarios, respectively. These quantities include the black hole mass, black hole spin, cloud mass, \(R_{\max}\), and the power of the quenching process.

\begin{table}[H]
\centering
\begin{tabular}{|c|c|c|c|c|c|}
\hline
$\lambda_{\rm Edd}$
& $\dot{M}_{\rm BH}~[M_{\odot}\rm yr^{-1}]$
& $\dot{M}_{c}~[M_{\odot}\rm yr^{-1}]$
& $\dot{a}_{*}~[\rm yr^{-1}]$
& $\dot{R}_{\max}~[\rm yr^{-1}]$
& $\dot{P}_{\rm QSR}~[M_{\odot}\rm yr^{-2}]$ \\
\hline
$0.1$
& $1.18\times10^{-3}$
& $-1.21\times10^{-12}$
& $6.189\times10^{-10}$
& $-6.214\times10^{-8}$
& $-2.038\times10^{-12}$ \\

$0.5$
& $5.88\times10^{-3}$
& $-2.78\times10^{-12}$
& $3.126\times10^{-9}$
& $-2.58\times10^{-7}$
& $-6.085\times10^{-11}$ \\

$0.99$
& $1.16\times10^{-2}$
& $-8.94\times10^{-12}$
& $6.198\times10^{-9}$
& $-5.105\times10^{-7}$
& $-2.241\times10^{-10}$ \\
\hline
\end{tabular}
\caption{Late-time secular evolution rates for different values of
the Eddington ratio $\lambda_{\rm Edd}$ for the scalar AmQSr.}
\label{tab:sca_estimates}
\end{table}

\begin{table}[H]
\centering
\begin{tabular}{|c|c|c|c|c|c|}
\hline
$\lambda_{\rm Edd}$
& $\dot{M}_{\rm BH}~[M_{\odot}\rm yr^{-1}]$
& $\dot{M}_{c}~[M_{\odot}\rm yr^{-1}]$
& $\dot{a}_{*}~[\rm yr^{-1}]$
& $\dot{R}_{\max}~[\rm yr^{-1}]$
& $\dot{P}_{\rm QSR}~[M_{\odot}\rm yr^{-2}]$ \\
\hline
$0.1$
& $1.17\times10^{-3}$
& $-1.81\times10^{-12}$
& $6.26\times10^{-10}$
& $-2.98\times10^{-7}$
& $-1.35\times10^{-12}$ \\

$0.5$
& $5.88\times10^{-3}$
& $-2.54\times10^{-11}$
& $3.13\times10^{-9}$
& $-1.63\times10^{-6}$
& $-2.11\times10^{-11}$ \\

$0.99$
& $1.16\times10^{-2}$
& $-1.23\times10^{-10}$
& $6.19\times10^{-9}$
& $-3.52\times10^{-6}$
& $-2.49\times10^{-10}$ \\
\hline
\end{tabular}
\caption{Late-time secular evolution rates for different values of
the Eddington ratio $\lambda_{\rm Edd}$ for the vector AmQSr.}
\label{tab:vec_estimates}
\end{table}

We find that the overall trends and orders of magnitude of the corresponding quantities are broadly similar in the scalar and vector cases. However, within each scenario, the secular evolution rates exhibit a clear dependence on the accretion rate. In particular, we find that the absolute values of the secular rates of change of all the dynamical quantities increase with increasing accretion rate. This is expected, as a higher accretion rate leads to faster secular evolution during the quasi-steady phase. Specifically, the black hole mass and spin increase during this phase, whereas the cloud mass, quenching power ($P_{\rm QSR}$), and \(R_{\max}\) decrease. Here, the quenching power is defined as the rate of energy extraction from the boson cloud through fermionic pair production:
\begin{align}
P_{\rm QSR} = 2E_f\int_{r_g\leq r \leq r_gR_{\rm max}} \Gamma_{s/v}d^3x
\end{align}
Consequently, the magnitude of the corresponding secular rates increases with increasing accretion.

It is important to note that the late-time secular rates remain remarkably stable throughout the simulated time interval. This stability allows us to extend the numerical results to astrophysical timescales using a semi-analytical approach. However, as the black hole mass increases over astrophysical timescales, the gravitational coupling \(\alpha_g\) also increases, which eventually makes superradiance inefficient. Nevertheless, as long as the black hole mass remains within the same order of magnitude as its initial value, we expect the extracted secular rates to remain applicable and provide a reliable basis for our semi-analytical extensions.
\section{Summary and Conclusion}
\label{sec:conc}
In this work, we have investigated the effects of accretion on quenched superradiance around black holes, considering both scalar- and vector-mediated scenarios. In particular, we have explored the interplay between superradiance, fermion production, and black-hole accretion, where the quenching of superradiance is facilitated by fermion-boson interactions. We consider a thin, radiatively efficient, equatorial, prograde accretion disc, with its angular momentum aligned with the spin of the black hole. We begin by investigating the evolution in the absence of accretion and demonstrate that the quenched superradiance scenario reproduces the characteristic features of the conventional superradiance scenario. For both scalar and vector cases, we find that increasing the interaction strength between the bosons and fermions slightly shortens the duration of the growth phase while significantly increasing the duration of the balanced phase. Furthermore, even after superradiance ceases due to the black-hole spin falling below the superradiance threshold, the quenching process, mediated by fermion production, can continue for a considerably longer period. However, the fermion production rate gradually decreases during the depletion phase, resulting in a corresponding reduction in the fermion energy and differential fermion flux.

We subsequently incorporate accretion into the system and investigate three benchmark values of the Eddington ratio, namely, \(\lambda_{\rm Edd}=0.1\), \(0.5\), and \(0.99\). We find that, for both scalar- and vector-mediated quenched superradiance, the growth and balanced phases remain largely unaffected by the inclusion of accretion for the parameter choices considered. The depletion phase, however, exhibits a significant modification. As the black hole continues to accrete matter, its spin gradually increases and can once again exceed the superradiance threshold, thereby reactivating superradiance. The subsequent spin-down induced by superradiance, followed by renewed spin-up due to accretion, can lead to repeated cycles of superradiance activation and deactivation. This gives rise to an additional quasi-steady phase beyond the three conventional phases of quenched superradiance: growth, balanced evolution, and depletion.

An important numerical challenge in resolving this additional phase is the presence of widely separated dynamical timescales. In particular, for the benchmark cases considered in this study, resolving the activation and deactivation cycles of superradiance requires numerical timesteps as small as \(10\)--\(100\) seconds. Consequently, evolving the system numerically over astrophysical timescales becomes computationally extremely expensive. To overcome this limitation, we adopt a two-step approach. First, we numerically evolve the system over timescales ranging from hundreds to thousands of years and extract the secular late-time evolution rates of the relevant dynamical quantities. We then use these rates to construct a semi-analytical description of the subsequent evolution, extending the analysis to astrophysical timescales.

Our results reveal an important distinction between the isolated and accretion-modified quenched superradiance scenarios. In the absence of accretion, the fermion energy and differential fermion flux gradually decrease during the depletion phase. In contrast, accretion can sustain fermion production during the quasi-steady phase, allowing the fermion energy and differential flux to remain at approximately constant values, significantly higher than their corresponding late-time values in the absence of accretion. This is the central result of our study. While isolated quenched superradiance may produce a relatively short-lived burst of fermions, the inclusion of accretion can lead to a quasi-steady fermion emission scenario, with a sustained flux directed towards the observer. Thus, accretion can fundamentally alter the late-time observational signatures of quenched superradiance.

We also note a few approximations adopted in the present analysis. Throughout this study, we fix the fermion mass to \(10^{-6}\,\mathrm{eV}\). Different choices of the fermion mass would modify the quenching threshold and, consequently, the detailed evolution of the system. Furthermore, our benchmark scenarios consider a supermassive black hole with an initial mass of the order of \(10^6\,M_\odot\) and an initial dimensionless spin of \(0.9\). Varying these parameters would naturally modify the detailed dynamics and characteristic timescales of the system, although we expect the qualitative conclusions regarding the interplay between accretion and quenched superradiance to remain applicable.

There are several interesting directions for future investigation. One possibility is to explore different forms of fermion-boson interactions beyond those considered in the present work. Such interactions could modify the fermion production rate and potentially lead to a richer phenomenology of quenched superradiance. Moreover, our analysis is based on a thin accretion disc model. It would be interesting to investigate more complicated accretion scenarios and explore their compatibility with the accretion-modified quenched superradiance framework. Another interesting direction would be to extend the analysis to a population of astrophysical black holes with different masses and spins, allowing us to investigate the possible observational signatures across a wider range of astrophysical environments.

To conclude, accretion-modified quenched superradiance provides a more comprehensive framework for studying the evolution of black-hole superradiance in astrophysical environments than the isolated quenched superradiance scenario. In particular, the possibility of sustained fermion emission opens up an interesting avenue for investigating potential interactions between neutrinos and ultra-light bosons in the vicinity of observed supermassive black holes. Applying this framework to astrophysical black-hole populations, while accounting for their measured masses and spins, could provide a complementary approach to probing such interactions and their possible observational signatures.

 

\bibliographystyle{JHEP}
\bibliography{Combined_References.bib}

\end{document}